\documentclass[aps,prl,reprint,amsmath,amssymb,nofootinbib,floatfix]{revtex4-2}
\usepackage{graphicx}
\usepackage{physics}
\usepackage{slashed}
\usepackage{bm}
\usepackage{booktabs}
\usepackage[colorlinks=true,
            linkcolor=blue,
            citecolor=blue,
            urlcolor=blue]{hyperref}

\begin{document}

\title{Quantum Evolution of Vortex Wave Packets in External Strong Fields}

\author{Shiyu Liu$^{1}$}
\author{Xuesong Geng$^{1}$}
\author{Liangliang Ji$^{1}$}
\email{jill@siom.ac.cn}
\affiliation{$^{1}$State Key Laboratory of Ultra-intense Laser Science and Technology, 
Shanghai Institute of Optics and Fine Mechanics (SIOM), Chinese Academy of Sciences, Shanghai 201800, China}

\date{\today}

\begin{abstract}
We develop a semiclassical 3D particle-in-cell (PIC) framework to simulate 
relativistic quantum wave-packet evolution in dynamic laser wakefields, 
resolving centroid motion and helical phase topology. 
A vortex electron with momentum $500\,\mathrm{keV}/c$ and orbital angular momentum (OAM) $4\hbar$ 
is accelerated above $11\,\mathrm{MeV}$ and compressed by wake focusing. 
On-axis injection preserves $91\%$ of the initial mode by symmetry, while off-axis injection causes OAM tilt and mode mixing. 
Parameter scans find a low-density, $a_0=2$ window balancing 
gradient, injection tolerance, and minimal self-injection.
\end{abstract}
\maketitle

\emph{Introduction.---}Vortex particles carry intrinsic orbital angular momentum (OAM) and are 
characterized by helical wavefronts $\exp(i\ell\phi)$ winding around a phase singularity, where $\phi$ is 
the azimuthal angle and $\ell\hbar$ is the OAM projection 
along the propagation axis \cite{allen1992orbital,bliokh2017theory,ivanov2022promises}. 
This helical phase and the associated ring-like probability density give the wave packet a distinct 
internal structure. As a controllable quantum degree of freedom, intrinsic OAM has broad applications 
in electron microscopy, magnetic sensing, and quantum information\cite{bliokh2017theory}. 
It also provides new ways to control 
scattering amplitudes, angular-momentum transfer, and excitation channels in nuclear, strong-field, 
and particle physics \cite{ivanov2022promises,wu2022dynamical,PhysRevLett.131.202502,5md2-ngcf,PhysRevD.94.076001,PhysRevD.85.076001,PhysRevLett.133.265001,qrfd-9356,h5bv-6sl5,bu2024generation,PhysRevD.109.016005,PhysRevLett.134.153802}.

Extending these applications to the MeV--GeV regime requires relativistic vortex beams. 
While high-energy vortex photons can be generated by Compton or Thomson scattering \cite{jentschura2011generation,jentschura2011compton,taira2017gamma,chen2019generation,PhysRevD.109.016005,PhysRevLett.134.153802}, vortex electrons are typically produced at low energies using phase plates, fork gratings, or electron optics \cite{bliokh2017theory,bu2024generation,floettmann2020quantum}. 
A promising way to reach higher energies is to accelerate pre-formed low-energy vortex states in conventional 
radio-frequency accelerators \cite{gsrz-cscl,meng2025relativistic,murtazin2026photon},
although their relatively low gradients require large facilities. 
As a compact alternative, laser wakefield accelerators (LWFAs)~\cite{tajima1979laser,mangles2004monoenergetic,geddes2004high,faure2004laser} 
provide much higher accelerating gradients of $10$--$100\,\mathrm{GV/m}$ and strong transverse focusing 
inside a nonlinear plasma bubble, offering a possible route to table-top relativistic vortex sources\cite{bu2026wakefield,huang2026stationary}. 
In any acceleration scheme, the key requirement is to increase the particle energy without destroying its internal vortex structure.

However, describing how a finite-width vortex wave packet evolves in realistic external fields that vary in space and time 
remains a major theoretical challenge. 
Because a vortex wave packet has a finite spatial size, different parts of the packet experience 
different local fields at the same time whenever strong spatial gradients or rapid temporal changes are present. 
Previous studies, covering uniform fields, solenoids, and linear accelerators \cite{gsrz-cscl,meng2025relativistic,murtazin2026photon} as well as recent models of plasma wakefields \cite{bu2026wakefield,huang2026stationary}, have been limited to idealized, stationary, or strictly axisymmetric analytical fields.

Existing theoretical methods have clear limitations. Tracking operator expectation values 
with semiclassical equations \cite{gsrz-cscl,PhysRevLett.119.243903,PhysRevLett.121.043202} gives only the mean OAM 
precession and centroid trajectory, and cannot describe internal wave-packet deformation or azimuthal mode redistribution. 
On the other hand, solving the Dirac or quasi-relativistic wave equations \cite{PhysRevA.86.012701,PhysRevLett.119.030401,PhysRevA.95.063812,bu2026wakefield,huang2026stationary} relies strongly on 
exact field symmetries to make analytical or numerical solutions feasible. In realistic accelerators, and especially in the 
steep, dynamic fields of LWFAs, space-time field variations or off-axis displacement commonly break cylindrical symmetry. 
Direct full-wave simulations then become computationally impractical because of the large scale difference between macroscopic acceleration distances and the microscopic de Broglie wavelength. 
Therefore, a unified framework that simultaneously tracks the relativistic center-of-mass trajectory and the 
internal quantum phase topology in complex external fields is still lacking.

\begin{figure}[t]
    \centering
    \includegraphics[width=\columnwidth]{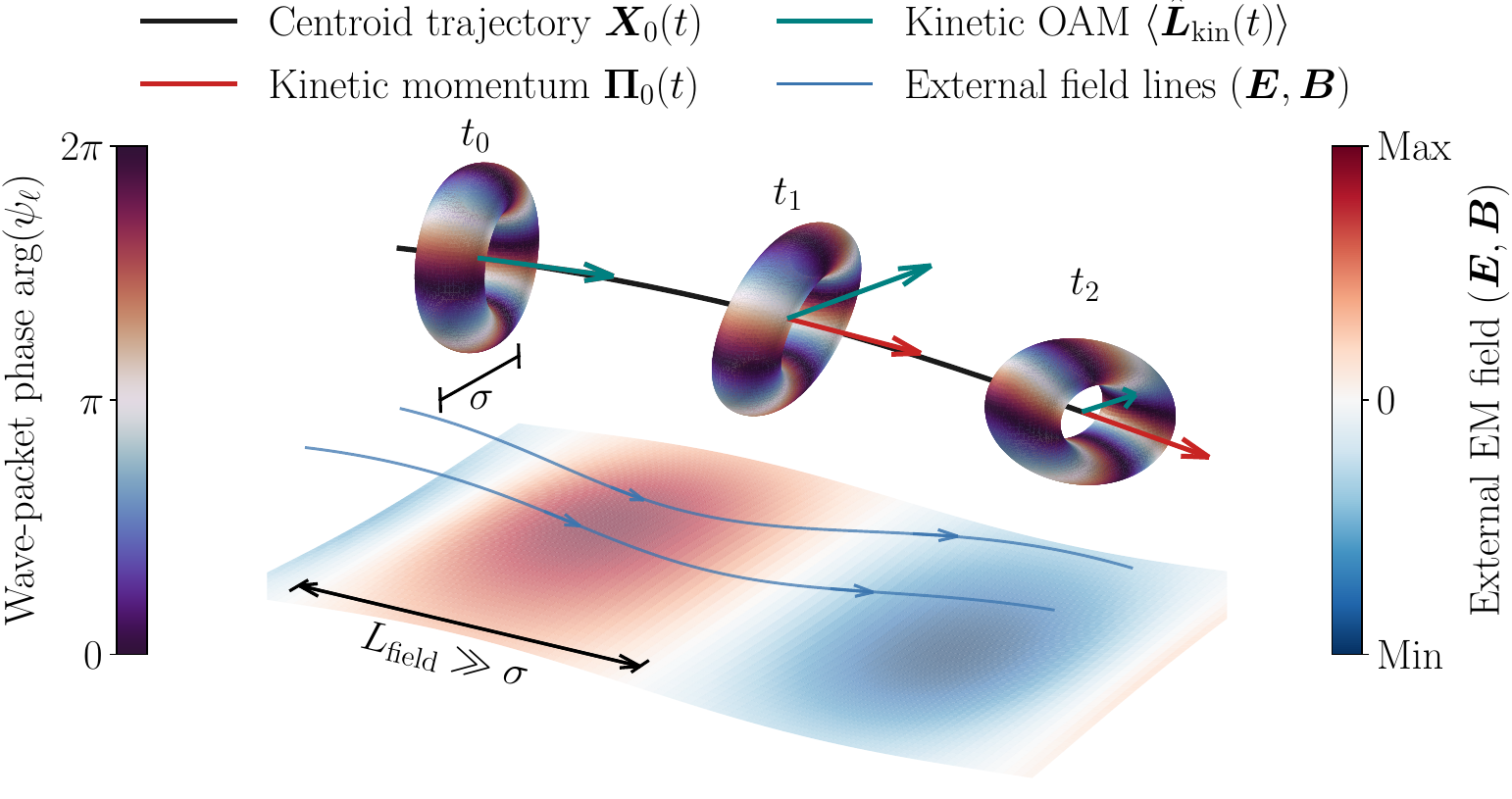}
    \caption{Schematic of the multiscale TGA framework for relativistic vortex wave-packet evolution. 
    A localized vortex wave packet $\psi_\ell$ of transverse width $\sigma$ moves through a macroscopic external 
    electromagnetic field $(\vb{E}, \vb{B})$ with spatial scale $L_{\mathrm{field}} \gg \sigma$. 
    The wave-packet centroid follows the classical relativistic trajectory $\vb{X}_0(t)$ (black line) with kinetic 
    momentum $\vb*{\Pi}_0(t)$ (red arrows). Along the trajectory ($t_0 \to t_1 \to t_2$), local spatial field gradients 
    deform the ring-like density envelope and modify the helical wavefront phase $\arg(\psi_\ell)$ (left color bar), 
    causing the expectation value of the kinetic orbital angular momentum $\langle\vb{L}_{\mathrm{kin}}(t)\rangle$ (cyan arrows) to 
    tilt away from $\vb*{\Pi}_0(t)$ and change in magnitude.}
    \label{fig:schematic}
\end{figure}

In this Letter, we solve this multiscale problem by extending the semiclassical 
thawed Gaussian approximation (TGA) \cite{heller1975time,littlejohn1986semiclassical,lasser2020computing,jl2023family,GENG2027110474} 
to higher-order topological vortex states and coupling it directly with macroscopic PIC simulations. 
Figure~\ref{fig:schematic} illustrates the physical picture of our framework. Using the natural 
scale separation between the macroscopic electromagnetic field variation length $L_{\mathrm{field}}$ and the microscopic 
wave-packet width $\sigma$ ($L_{\mathrm{field}} \gg \sigma$), we expand the external fields $(\vb{E}, \vb{B})$ locally around 
the moving wave-packet center. Instead of solving full-wave equations on an impractically fine spatial grid, the TGA propagates the 
finite-width vortex wave packet $\psi_\ell$ along its classical relativistic centroid trajectory $\vb{X}_0(t)$ 
with kinetic momentum $\vb*{\Pi}_0(t)$. As the wave packet moves, its Gaussian width, ring-like profile, and helical 
phase $\arg(\psi_\ell)$ evolve dynamically in response to the local field gradients across $\sigma$. This co-moving wave-packet 
evolution directly shows how external fields tilt and change the expectation value of the kinetic OAM 
$\langle\bm{L}_{\mathrm{kin}}(t)\rangle$ relative to the propagation direction $\vb*{\Pi}_0(t)$, 
connecting macroscopic plasma electrodynamics with microscopic quantum wave functions. 

Applying this method to a realistic LWFA setup, we identify the main physical mechanisms that control 
vortex wave-packet dynamics: (i) for on-axis injection, symmetry protects and preserves the initial 
vortex mode; (ii) the strong transverse focusing of the wakefield compresses the wave packet toward a quasi-stationary 
transverse profile; and (iii) off-axis injection breaks cylindrical symmetry, causing wave-packet deformation and 
strong redistribution among azimuthal OAM modes. Our results provide a general theoretical tool for structured 
quantum wave packets in complex external fields, and define the laser--plasma operating window and injection tolerances needed to preserve wave packet 
topology in plasma accelerators.

\emph{Semiclassical wave-packet dynamics.---}When spin and radiation reaction are neglected, 
the scalar wave function in natural units obeys the spinless 
Salpeter equation $i\partial_t\psi(\vb{x},t)=\hat H(t)\psi(\vb{x},t)$, with 
Hamiltonian $\hat H(\vb{x},\hat{\vb p},t)=\sqrt{m^2+\hat{\vb\pi}^2}+q\Phi(\vb{x},t)$, 
where $\hat{\vb p}=-i\boldsymbol\nabla$ is the canonical 
momentum and $\hat{\vb\pi}=\hat{\vb p}-q\vb A(\vb{x},t)$ is the kinetic momentum. 
In the TGA~\cite{heller1975time,littlejohn1986semiclassical,lasser2020computing,jl2023family}, 
we expand the classical Hamiltonian to second order around the phase-space centroid 
$\vb{\Gamma}_0(t)=(\vb X_0,\vb P_0)^T$ as $H(\vb\Gamma,t)\simeq H_0+\partial_iH\,\delta\Gamma_i +\frac{1}{2}H_{ij}(t)\delta\Gamma_i\delta\Gamma_j$, 
where $\delta\vb\Gamma=\vb\Gamma-\vb\Gamma_0$ and 
$H_{ij}=\partial^2 H/\partial\Gamma_i\partial\Gamma_j|_{\vb\Gamma_0}$. 
The centroid follows Hamilton's equations, $\dot{\vb X}_0=\partial_{\vb p} H|_{\vb\Gamma_0}$ 
and $\dot{\vb P}_0=-\partial_{\vb x} H|_{\vb\Gamma_0}$. 
The TGA remains accurate when the packet is narrow compared 
with the field variation scale $L_{\rm field}$ and its momentum spread $\Delta\pi$ is 
small relative to the centroid kinetic momentum $\vb\pi_c$~\cite{heller1975time,littlejohn1986semiclassical,lasser2020computing,jl2023family}:
\begin{equation}
 \frac{\sigma}{L_{\rm field}}\ll1,\qquad
 \frac{\Delta\pi}{|\vb\pi_c|}\ll1.
 \label{eq:validity}
\end{equation}
We also impose $\Delta\pi/m\ll 1$ to keep the single-particle Salpeter description within its valid regime, rather than for the TGA itself. While Eq.~\eqref{eq:validity} gives the local scale-separation conditions, long-time accuracy is determined by the time-integrated third-order Hamiltonian remainder, which we verify quantitatively in Sec.~\ref{sec:S4} of the Supplemental Material.

We initialize a Gaussian packet with width $\sigma_0$, centroid kinetic momentum $\vb\Pi_0$, 
and a gauge-covariant Wilson-line phase, $\psi_0(\vb x,0)\propto\exp[-\vb*\xi^2/(2\sigma_0^2) 
+i\vb\Pi_0\!\cdot\!\vb\xi +iq\int_{\vb X_0}^{\vb x}\vb A(\vb x',0)\cdot d\vb x']$, 
where $\vb*\xi=\vb x-\vb X_0(t)$ and the integral follows a straight path. 
Expanding $\vb A$ to first order across the narrow packet gives a linear 
phase $q\vb A(\vb X_0,0)\cdot\vb*\xi$ and a quadratic phase $\frac{1}{2}q\vb*\xi^TD_{0,s}\vb*\xi$, 
where $D_{0,s}=D_s(0)$ is the initial symmetrized spatial derivative $D_s(t)=\frac{1}{2}[D(t)+D^T(t)]$ 
with $D_{ij}(t)=\partial_j A_i(\vb X_0(t),t)$. Under the quadratic Hamiltonian, 
the packet keeps its Gaussian form and evolves as
\begin{equation}
 \psi_0(\vb x,t)\propto\exp\left\{i\left[\frac{1}{2}\vb*\xi^T C(t)\vb*\xi
 +\vb P_0(t)\!\cdot\!\vb*\xi+S_c(t)\right]\right\},
 \label{eq:propagated_gaussian}
\end{equation}
where $S_c(t)$ is the classical action, $\vb P_0(0)=\vb\Pi_0+q\vb A(\vb X_0,0)$, and $C(t)=R(t)Q^{-1}(t)$. The complex matrices $Q$ and $R$ obey
\begin{align}
    \dot Q=H_{px}Q+H_{pp}R,\qquad \dot R=-H_{xx}Q-H_{xp}R\label{eq:matrixQR},
\end{align}
with initial conditions $Q(0)=\sigma_0 I$ and $R(0)=(i/\sigma_0)I+q\sigma_0D_{0,s}$ that set the initial quadratic phase~\cite{heller1975time,littlejohn1986semiclassical,lasser2020computing,jl2023family}.

A vortex packet of order $|\ell|$ is constructed from $\psi_0$ by introducing an auxiliary parameter $\lambda$:
\begin{align}
 &\psi_\ell(\vb x,0)\propto\left.\partial_\lambda^{|\ell|}\mathcal G_\ell(\vb x,\lambda;0)\right|_{\lambda=0},\notag\\
 &\mathcal G_\ell(\vb x,\lambda;0)=e^{\lambda\vb u_\ell^T\vb\xi}\psi_0(\vb x,0),
 \label{eq:vortex_initial}
\end{align}
where $\vb u_\ell=\vb e_1+i\,\mathrm{sgn}(\ell)\vb e_2$, and $(\vb e_1,\vb e_2,\vb n_0)$ forms a 
right-handed triad with $\vb n_0=\vb\Pi_0/|\vb\Pi_0|$. 
Because $\lambda$ does not enter the Hamiltonian, $\partial_\lambda$ commutes with time evolution, 
giving the evolved state in closed form:
\begin{align}
 \psi_\ell(\vb x,t)&\propto\mathcal P_\ell\!\left(\vb g^T\vb\xi,J\right)\psi_0(\vb x,t),\notag\\
 \mathcal P_\ell(a,J)&=|\ell|!\sum_{n=0}^{\lfloor|\ell|/2\rfloor}
 \frac{(iJ/2)^n a^{|\ell|-2n}}{n!(|\ell|-2n)!},
 \label{eq:vortex_propagation}
\end{align}
with $\vb g(t)=\sigma_0Q^{-T}(t)\vb u_\ell$ 
and $J(t)=\frac{i}{2}\sigma_0^2\vb u_\ell^TQ^{-1}(t)Q^*(t)\vb u_\ell$. 
This polynomial-Gaussian form gives the internal vortex structure directly 
without solving the full wave equation in the PIC fields.

The kinetic OAM is obtained from the 
same matrices $Q$ and $R$. Defining $W=R-qDQ$, we obtain
\begin{align}
 \left\langle(\hat{\vb L}_{\rm kin})_i\right\rangle
 &=\frac{1}{2}\epsilon_{ijk}\mathrm{Re}\left[(QW^\dagger)_{jk}\right]\notag\\
 &\quad +\frac{|\ell|}{2}\mathrm{Re}\left\{\left[(Q\vb u_\ell^*)\times(W^*\vb u_\ell)\right]_i\right\}.
 \label{eq:kinetic_oam}
\end{align}
Replacing $W$ with $R$ gives the corresponding canonical OAM; distinguishing between the two is 
essential in an electromagnetic field. We verify Eqs.~\eqref{eq:propagated_gaussian}--\eqref{eq:kinetic_oam} against 
exact 3D relativistic quantum solutions in a uniform magnetic field and an intense plane-wave 
laser pulse (Sec.~\ref{sec:S1} of the Supplemental Material).

To apply Eqs.~\eqref{eq:propagated_gaussian}--\eqref{eq:kinetic_oam} to realistic wakefields, we extend the 3D PIC 
code $\lambda\mathrm{PIC}$~\cite{GENG2027110474}. 
Standard PIC codes only push point-like classical particles using local $(\vb{E},\vb{B})$ fields. 
We rewrite the TGA equations in terms of $(Q, W)$, which depend only on $(\vb{E},\vb{B})$ and their first-order 
spatial gradients rather than gauge potentials, 
and advance $(Q, W)$ together with $(\vb{X}_0, \vb*{\Pi}_0)$ using a linearized drift--kick--drift Boris 
pusher (Sec.~\ref{sec:S2} of the Supplemental Material). For passive vortex test particles, we also interpolate the 
3D field gradients $(\partial_j E_i, \partial_j B_i)$ at the centroid, evolve the temporal-gauge 
vector potential $\vb{A}$ ($\partial_t\vb{A}=-\vb{E}$) synchronously in the PIC simulation, 
and compute its gradients $\partial_j A_i$ to reconstruct $R$ and the wave-function phase.

\emph{Vortex wave-packet evolution and OAM dynamics.---}
Using this coupled TGA--PIC framework, we simulate a matched 3D circularly polarized (CP) LWFA~\cite{lu2007generating} in a uniform plasma with density $n_e/n_c=0.002$, where $n_c$ is the critical density. The drive laser has wavelength $\lambda_0=800\,\mathrm{nm}$, normalized amplitude $a_0=2.0$, and matched spot size $w_0=R_b=2\sqrt{a_0}/k_p\simeq 8.05\,\mu\mathrm{m}$, where $R_b$ is the bubble radius and $k_p$ is the plasma wave number; the simulation uses $50\,\mathrm{nm}$ cubic grid cells. Once the blowout bubble stabilizes at $t_0=210\,\mathrm{fs}$, we inject vortex electrons with topological charge $\ell=4$, initial momentum $p_c=500\,\mathrm{keV}/c$ (kinetic energy $E_k\simeq 204\,\mathrm{keV}$), and Gaussian width $\sigma_0=1.0\,\mathrm{nm}$, giving a transverse rms radius $r_{\mathrm{rms}}=\sqrt{|\ell|+1}\,\sigma_0\simeq 2.24\,\mathrm{nm}$. The electrons are placed in the accelerating half of the bubble at normalized longitudinal position $\xi_{\mathrm{rel}}=0.55$ (from $\xi_{\mathrm{rel}}=0$ at the rear peak of $E_x$ to $\xi_{\mathrm{rel}}=1$ at the bubble center), at initial radial offsets $r_0=0$ (on axis) and $r_0=1.0, 2.0\,\mu\mathrm{m}$ (off axis), and are tracked for $\Delta t=400\,\mathrm{fs}$. These parameters are chosen because such low-energy, nanometer-scale vortex electrons can already be reliably produced in laboratories~\cite{bliokh2017theory,ivanov2022promises}.

\begin{figure}
    \centering
    \includegraphics[width=\columnwidth]{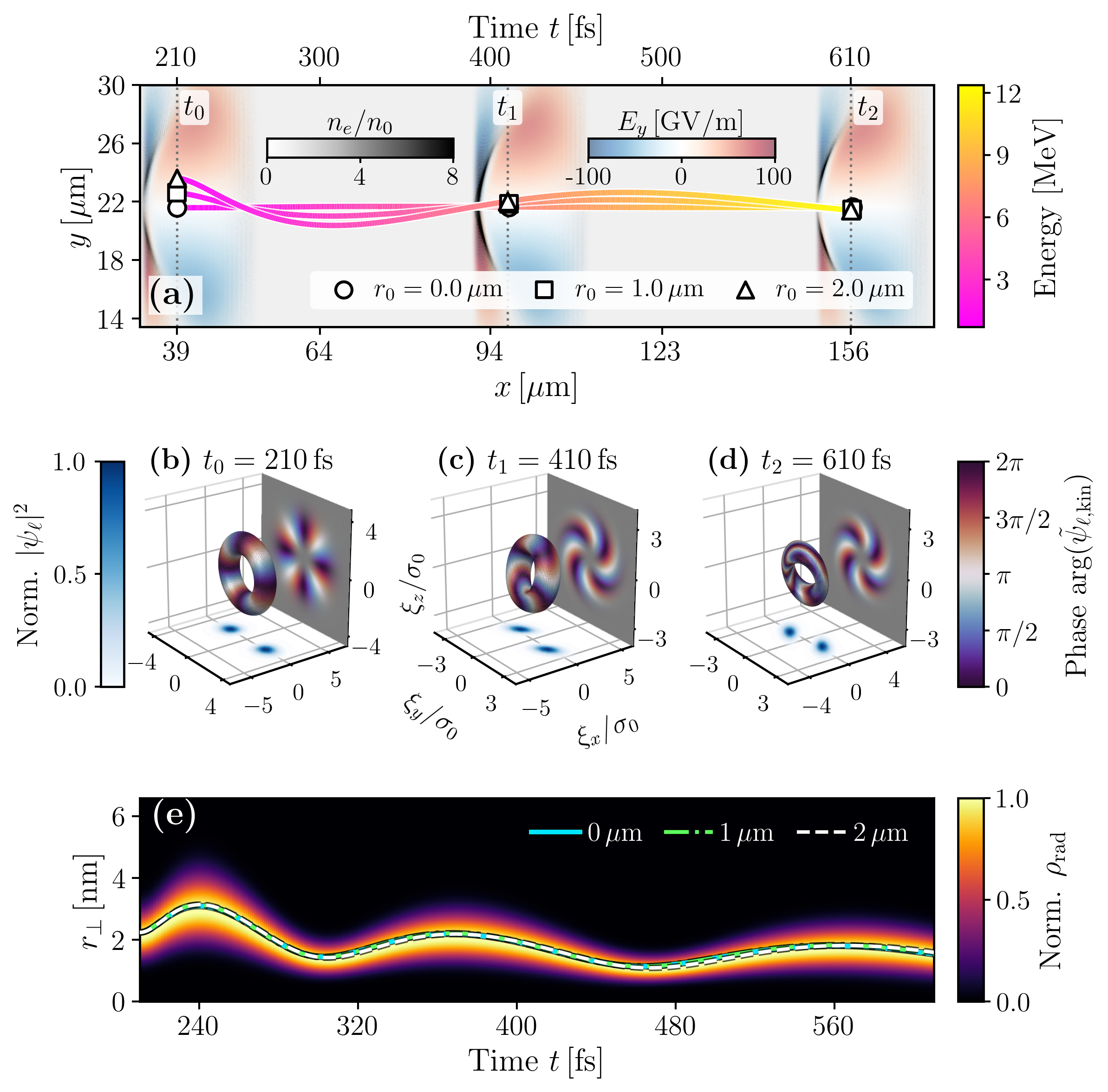}
    \caption{Spatiotemporal evolution of $\ell=4$, $p_c=500\,\mathrm{keV}/c$ vortex electrons in a matched CP-LWFA ($n_e/n_c=0.002$, $a_0=2.0$, $\xi_{\mathrm{rel}}=0.55$). (a) Snapshots of $n_e/n_0$ and $E_y$ at $t_0=210$, $t_1=410$, and $t_2=610\,\mathrm{fs}$, with trajectories ($r_0=0, 1.0, 2.0\,\mu\mathrm{m}$) colored by energy. (b)--(d) Co-moving 3D density isosurfaces ($30\%$ of peak) for $r_0=2.0\,\mu\mathrm{m}$, colored by kinetic phase $\arg(\tilde{\psi}_{\ell,\mathrm{kin}})$, with transverse (back) and longitudinal (bottom) projections. (e) Normalized radial density $\rho_{\mathrm{rad}}(r_\perp,t)$ for $r_0=2.0\,\mu\mathrm{m}$ and rms radius $r_{\mathrm{rms}}(t)$ for all offsets.}
    \label{fig:strobe}
\end{figure}

Figure~\ref{fig:strobe} shows how the plasma bubble simultaneously accelerates, confines, and reshapes the 
vortex wave packet. Over $400\,\mathrm{fs}$, all three packets are steadily accelerated 
above $11\,\mathrm{MeV}$, while the off-axis electrons undergo macroscopic 
betatron oscillations [Fig.~\ref{fig:strobe}(a)]. 
Instead of spreading continuously due to free-space quantum diffraction, 
the wave packet is confined and stabilized by the wakefield [Fig.~\ref{fig:strobe}(e)]: after a brief initial expansion, 
the radial wakefield focusing field stops the spreading and drives damped transverse breathing oscillations. Because the 
effective transverse mass increases with the relativistic Lorentz factor $\gamma(t)$, the equilibrium width in the harmonic 
focusing potential decreases adiabatically as $\sigma_{\mathrm{eq}}\propto\gamma^{-1/4}$ (reducing $r_{\mathrm{rms}}$ 
to $\sim 1.5\,\mathrm{nm}$ at $t_2$), so the wakefield acts as an adiabatic quantum waveguide. Moreover, because the 
focusing gradient inside the bubble is nearly linear and uniform ($r_0\ll R_b$), all three initial offsets follow nearly 
identical radial breathing envelopes.

To visualize the physical wavefront without gauge-dependent phase terms from the vector potential $\vb{A}$, we transform the wave function to the local Fock--Schwinger gauge centered at $\vb{X}_0(t)$ (Sec.~\ref{sec:S3} of the Supplemental Material). The resulting co-moving 3D wave functions [Figs.~\ref{fig:strobe}(b)--\ref{fig:strobe}(d), shown for $r_0=2.0\,\mu\mathrm{m}$] show two distinct effects on the internal structure.
First, the central hollow core and the phase singularity remain intact during acceleration, 
showing that the vortex topology is robust against strong longitudinal acceleration; axisymmetric radial 
focusing only adds a quadratic radial phase chirp that twists the transverse phase into a spiral pattern without 
breaking azimuthal symmetry. Second, off-axis betatron motion introduces asymmetric coupling between 
transverse and longitudinal field gradients, which shears and tilts the 3D density torus in the $\xi_x$--$\xi_y$ 
plane and leads to azimuthal symmetry breaking.

\begin{figure}
    \centering
    \includegraphics[width=\columnwidth]{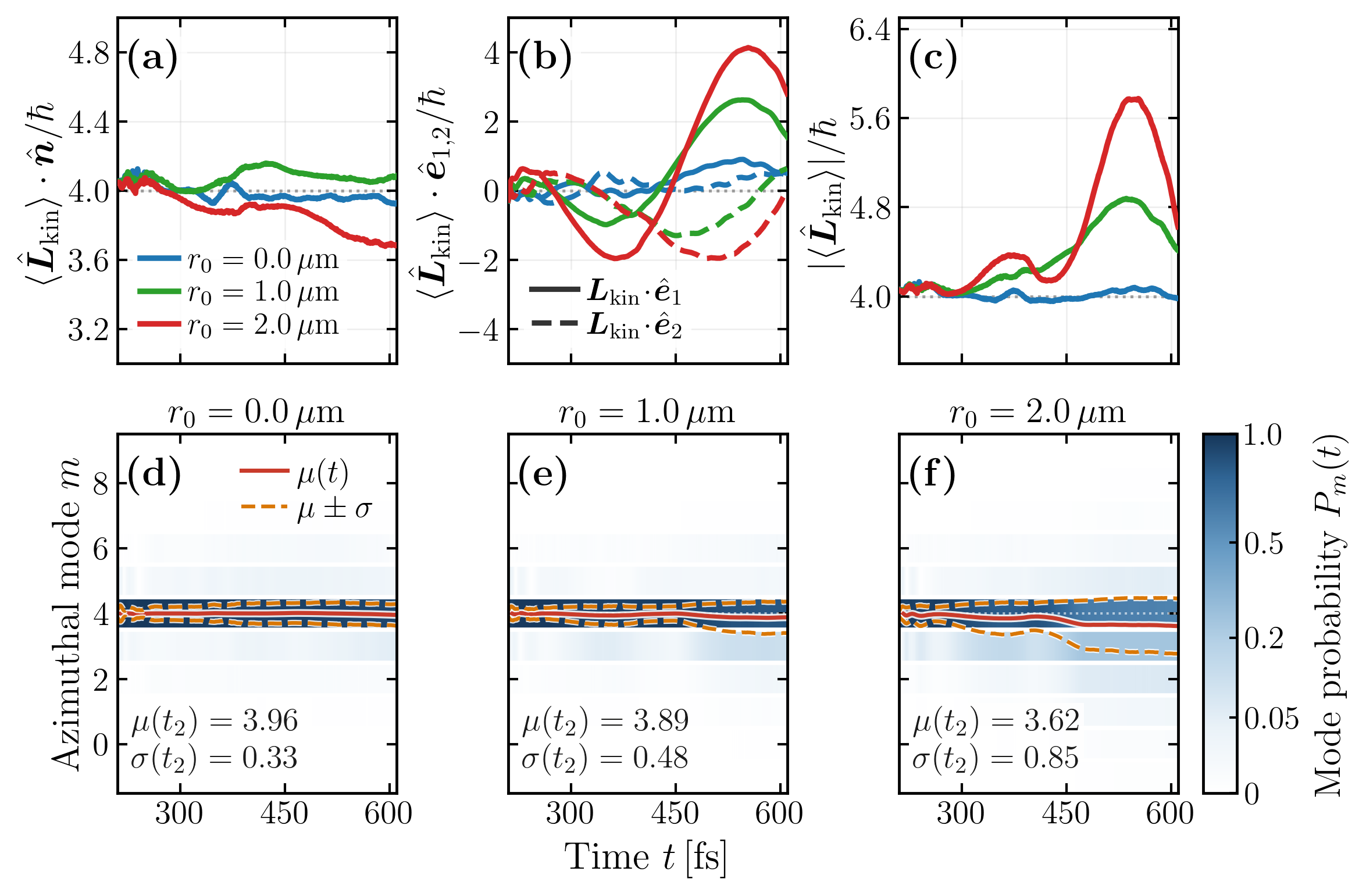}
    \caption{Kinetic OAM and mode spectrum for the trajectories in Fig.~\ref{fig:strobe}. (a) Longitudinal component $\langle\hat{\vb{L}}_{\mathrm{kin}}\rangle\cdot\hat{\vb{n}}/\hbar$, (b) transverse components along $\hat{\vb{e}}_{1,2}$, and (c) total magnitude $|\langle\hat{\vb{L}}_{\mathrm{kin}}\rangle|/\hbar$. (d)--(f) Gauge-invariant mode probabilities $P_m(t)$ for $r_0=0, 1.0, 2.0\,\mu\mathrm{m}$, showing $\mu(t)$ (red) and $\mu\pm\sigma$ (dashed orange); values at $t_2=610\,\mathrm{fs}$ are indicated.}
    \label{fig:oam_spec}
\end{figure}

This interplay between symmetry protection and off-axis shear controls the kinetic OAM dynamics in Fig.~\ref{fig:oam_spec}. Projecting $\langle\hat{\vb{L}}_{\mathrm{kin}}\rangle$ onto the instantaneous momentum triad $(\hat{\vb{e}}_1,\hat{\vb{e}}_2,\hat{\vb{n}})$ [Figs.~\ref{fig:oam_spec}(a)--\ref{fig:oam_spec}(c)] shows that on-axis injection keeps the OAM aligned with the propagation direction ($\langle\hat{\vb{L}}_{\mathrm{kin}}\rangle\cdot\hat{\vb{n}}\simeq 4\hbar$, with small transverse tilt). For off-axis injection, however, betatron motion generates large transverse OAM components, tilting $\langle\hat{\vb{L}}_{\mathrm{kin}}\rangle$ away from the propagation direction $\hat{\vb{n}}$ by up to $50^\circ$ at $r_0=2.0\,\mu\mathrm{m}$ and increasing its magnitude $|\langle\hat{\vb{L}}_{\mathrm{kin}}\rangle|$ well above $4\hbar$. Unlike classical spin precession, where the vector length is conserved, this change in $|\langle\hat{\vb{L}}_{\mathrm{kin}}\rangle|$ directly reflects field-induced wave-packet shear and deformation, which cannot be captured by point-like semiclassical OAM equations\cite{PhysRevLett.119.243903,PhysRevLett.121.043202}.

Notably, the mean longitudinal projection $\langle\hat{\vb{L}}_{\mathrm{kin}}\rangle\cdot\hat{\vb{n}}$ stays close to $4\hbar$ even at $r_0=2.0\,\mu\mathrm{m}$ [Fig.~\ref{fig:oam_spec}(a)], because symmetric spreading into neighboring sidebands partially cancels in the expectation value. Therefore, the mean longitudinal OAM alone does not reflect the true mode purity. To measure the topological fidelity directly, we decompose $\psi_\ell$ onto the gauge-invariant eigenfunctions of $\hat{L}_{\mathrm{kin},\zeta}=-i\partial_\phi-q\rho A_\phi$ around $\hat{\vb{n}}(t)$ (Sec.~\ref{sec:S3} of the Supplemental Material) to obtain the normalized mode probabilities $P_m(t)$ [Figs.~\ref{fig:oam_spec}(d)--\ref{fig:oam_spec}(f)]. For on-axis injection, rotational symmetry protects the state and retains $P_4=0.91$ despite the strong radial focusing, confirming that axisymmetric focusing preserves vortex purity. The initial mode also remains well preserved at $r_0=1.0\,\mu\mathrm{m}$ ($P_4=0.85$), showing a finite stability region near the axis. At $r_0=2.0\,\mu\mathrm{m}$, however, off-axis shear breaks cylindrical symmetry and shifts probability into neighboring sidebands ($m=2,3,5$), lowering $P_4$ to $0.6$. Thus, preserving a relativistic vortex electron requires suppressing symmetry-breaking transverse shear rather than only conserving the mean longitudinal OAM. This motivates a systematic study of how laser and plasma parameters control this injection window.

\begin{figure}
    \centering
    \includegraphics[width=\columnwidth]{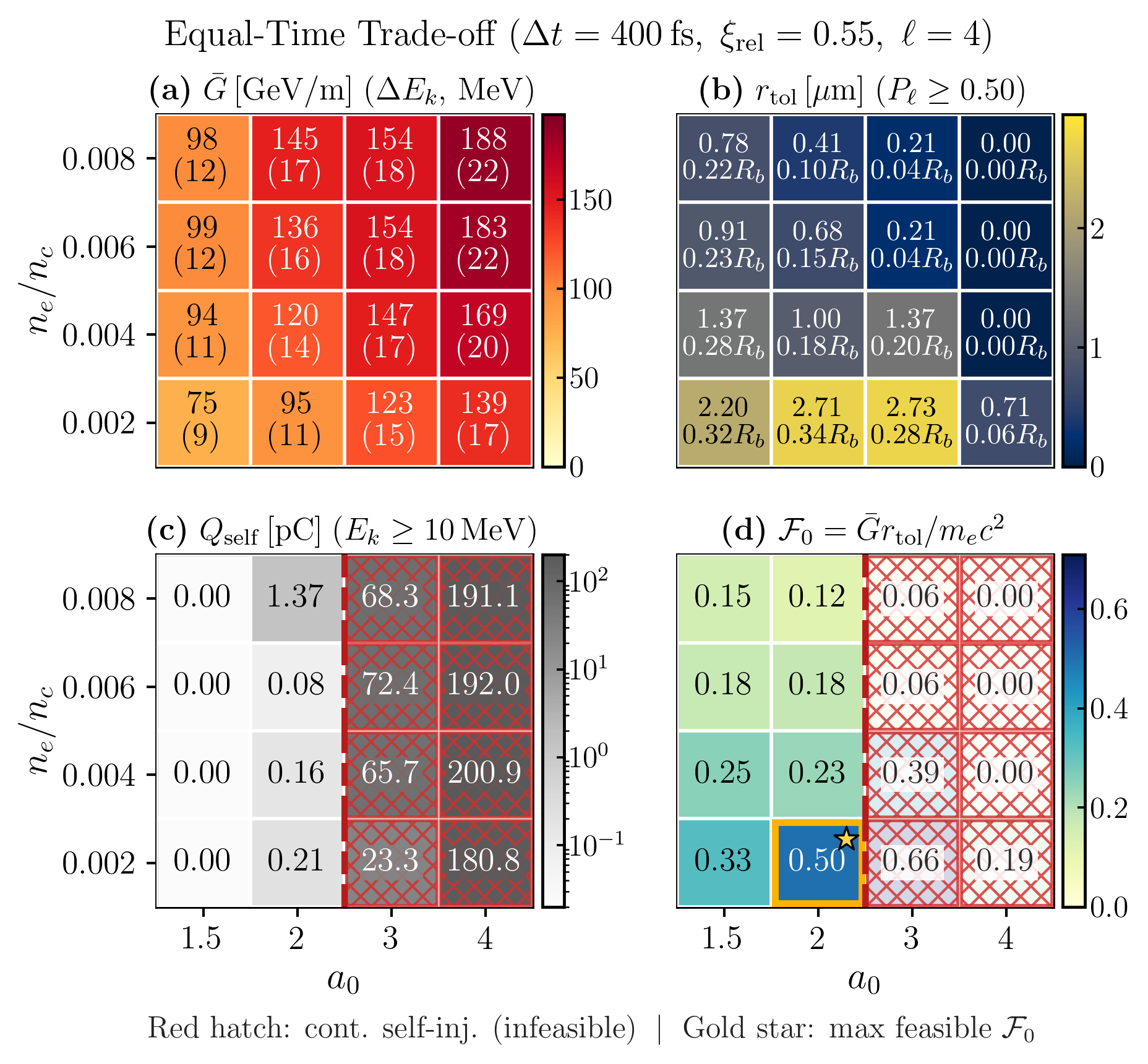}
    \caption{Equal-time ($\Delta t=400\,\mathrm{fs}$) phase diagrams 
    over $(n_e/n_c, a_0)$ at $\xi_{\mathrm{rel}}=0.55$, $\ell=4$, and $p_c=500\,\mathrm{keV}/c$. 
    (a) Average on-axis gradient $\bar{G}$ and energy gain $\Delta E_k$. 
    (b) Radial tolerance $r_{\mathrm{tol}}$ for $P_4\ge 0.5$ (also shown in units of $R_b$). 
    (c) Self-injected charge $Q_{\mathrm{self}}$ ($E_k\ge 10\,\mathrm{MeV}$); 
    red cross-hatching marks the infeasible continuous self-injection regime ($a_0\ge 3.0$). 
    (d) Figure of merit $\mathcal{F}_0$ [Eq.~\eqref{eq:fom}], maximized within the feasible regime at $(0.002, 2.0)$ (gold star).}
    \label{fig:tradeoff}
\end{figure}

\emph{Parameter-space trade-off and operating window.---}To see how laser and plasma parameters 
control this stability window, we scan 16 matched CP-LWFA cases across $n_e/n_c\in[0.002,0.008]$ 
and $a_0\in[1.5,4.0]$ for a fixed acceleration time $\Delta t=400\,\mathrm{fs}$ ($\xi_{\mathrm{rel}}=0.55$, 
$p_c=500\,\mathrm{keV}/c$, $\ell=4$, $r_0\in[0,3]\,\mu\mathrm{m}$). Figure~\ref{fig:tradeoff} shows a clear 
trade-off between acceleration gradient and vortex preservation. 
The average gradient $\bar{G}=\Delta E_k/\Delta x$ [Fig.~\ref{fig:tradeoff}(a)] increases with 
$n_e$ and $a_0$ following blowout scaling ($E_x\propto\sqrt{a_0 n_e}$, reaching $188\,\mathrm{GeV/m}$). 
In contrast, the radial tolerance $r_{\mathrm{tol}}$, defined as the largest continuous injection radius 
with $P_4\ge 0.5$ [Fig.~\ref{fig:tradeoff}(b)], shows the opposite trend.

Two physical mechanisms limit this vortex-preserving window. First, increasing the plasma 
density shrinks the bubble ($R_b\propto n_e^{-1/2}$) and increases the transverse focusing 
gradient ($\propto n_e$). This strengthens off-axis wave-packet shear and reduces $r_{\mathrm{tol}}$ 
from $2.7\,\mu\mathrm{m}$ at $(0.002,2.0)$ to $0.4\,\mu\mathrm{m}$ at $(0.008,2.0)$. 
Second, driving the wakefield above the self-injection threshold ($a_0\ge 3.0$) traps tens to 
hundreds of $\mathrm{pC}$ of background electrons [Fig.~\ref{fig:tradeoff}(c)]. These 
background electrons contaminate the vortex signal and strongly distort local wakefield symmetry 
through beam loading, causing $r_{\mathrm{tol}}$ to drop to zero at high $n_e$ and $a_0$.

To balance acceleration gradient, spatial tolerance, and beam purity, we define the dimensionless figure of merit
\begin{equation}
    \mathcal{F}_0=\frac{\bar{G}\,r_{\mathrm{tol}}}{m_e c^2},
    \label{eq:fom}
\end{equation}
which measures the accelerating potential across the radial tolerance $r_{\mathrm{tol}}$ in units of $m_e c^2$, and 
require no continuous self-injection during acceleration as a separate feasibility condition.
At $a_0=2.0$, the small residual charge ($Q_{\mathrm{self}}=0.2\,\mathrm{pC}$ at $n_e/n_c=0.002$) comes 
only from weak, one-time trapping as the laser enters the plasma and forms the bubble. During later propagation, 
this charge stays nearly constant and remains at the rear of the bubble with negligible beam loading, 
well separated from the vortex electrons in both space and energy. 
In contrast, continuous self-injection excludes the $a_0\ge 3.0$ region (red cross-hatching), 
even where $\mathcal{F}_0$ is large [e.g., $\mathcal{F}_0=0.66$ at $(0.002,3.0)$]. Within the feasible regime, 
Fig.~\ref{fig:tradeoff}(d) shows a clear optimum at $(n_e/n_c=0.002, a_0=2)$ ($\mathcal{F}_0=0.5$), 
combining $\sim 100\,\mathrm{GeV/m}$ acceleration with a multi-micrometer injection window ($r_{\mathrm{tol}}=2.7\,\mu\mathrm{m}$).

\emph{Discussion and conclusion.---}Our coupled TGA--PIC framework resolves both the 
relativistic centroid motion and the internal quantum phase topology of vortex electrons in dynamic 3D wakefields. 
In the optimal matched CP-LWFA ($n_e/n_c=0.002$, $a_0=2.0$), wakefield focusing compresses $\ell=4$ wave packets while 
symmetry keeps $P_4>0.9$ on axis and $P_4\ge 0.5$ within $r_{\mathrm{tol}}=2.7\,\mu\mathrm{m}$. In contrast, higher 
plasma densities or $a_0\ge 3$ reduce mode purity through steeper focusing gradients and beam loading. 
To verify that quadratic TGA truncation remains accurate beyond Eq.~\eqref{eq:validity}, we evaluate the cumulative third-order 
error in Sec.~\ref{sec:S4} of the Supplemental Material: over $400\,\mathrm{fs}$ at $|\ell|=4$, 
the nonperturbative Duhamel bound stays below $1.7\times 10^{-2}$, and betatron phase cancellation reduces the first-order 
Dyson amplitude to $(4.6\text{--}4.9)\times 10^{-3}$ (a fidelity loss of $\simeq 2\times 10^{-5}$).
The present model focuses on the orbital dynamics of the electron wave packet and neglects spin evolution and radiation effects. 
In the paraxial regime considered here, the orbital and spin dynamics are approximately decoupled: the orbital wave packet 
propagates independently, while the spin evolves along the same classical trajectory according to the 
Thomas--Bargmann--Michel--Telegdi (T--BMT) equation. Transverse betatron oscillations generate radiation, 
but this effect decreases as the oscillation radius becomes smaller. Because the parameter range that preserves the dominant vortex mode 
lies close to the laser propagation axis, where transverse excursions remain small, neglecting betatron radiation is consistent 
with our description of efficient, vortex-preserving acceleration. 
In future work, we will extend this semiclassical model to include spin-dependent forces and spin--orbit coupling. 
We will also include radiation reaction and photon emission to test whether the vortex structure can be preserved over longer 
acceleration distances and at higher energies.

\emph{Acknowledgments.---}
We thank Igor P. Ivanov and Dmitry V. Karlovets for fruitful discussion and valuable suggestion regarding this work.
This work is supported by the National Natural Science Foundation of China (Grant No. 12388102), 
the Strategic Priority Research Program of the Chinese Academy of Sciences (Grant No. XDB0890000), 
the National Key R{\&}D Program of China (Grant No. 2022YFE0204800), 
and CAS Project for Young Scientists in Basic Research (Grant No. YSBR060).

\bibliographystyle{apsrev4-2}
\bibliography{ref}

\onecolumngrid
\clearpage

\setcounter{secnumdepth}{2}
\setcounter{section}{0}
\setcounter{subsection}{0}
\setcounter{equation}{0}
\setcounter{figure}{0}
\setcounter{table}{0}
\renewcommand{\thesection}{S\arabic{section}}
\renewcommand{\thesubsection}{\thesection.\arabic{subsection}}
\renewcommand{\theequation}{S\arabic{equation}}
\renewcommand{\thefigure}{S\arabic{figure}}
\renewcommand{\thetable}{S\arabic{table}}
\renewcommand{\theHsection}{S\arabic{section}}
\renewcommand{\theHsubsection}{S\arabic{section}.\arabic{subsection}}
\renewcommand{\theHequation}{S\arabic{equation}}
\renewcommand{\theHfigure}{S\arabic{figure}}
\renewcommand{\theHtable}{S\arabic{table}}

\phantomsection
\addcontentsline{toc}{part}{Supplemental Material}

\begin{center}
    {\large\bfseries Supplemental Material for ``Quantum Evolution of Vortex Wave Packets in External Strong Fields''}\\[8pt]
    Shiyu Liu$^{1}$, Xuesong Geng$^{1}$, and Liangliang Ji$^{1,*}$\\[4pt]
    {\small\itshape $^{1}$State Key Laboratory of Ultra-intense Laser Science and Technology,\\
    Shanghai Institute of Optics and Fine Mechanics (SIOM), Chinese Academy of Sciences, Shanghai 201800, China}
\end{center}
\vspace{8pt}

\begin{figure}[tbp]
    \centering
    \includegraphics[width=0.98\textwidth]{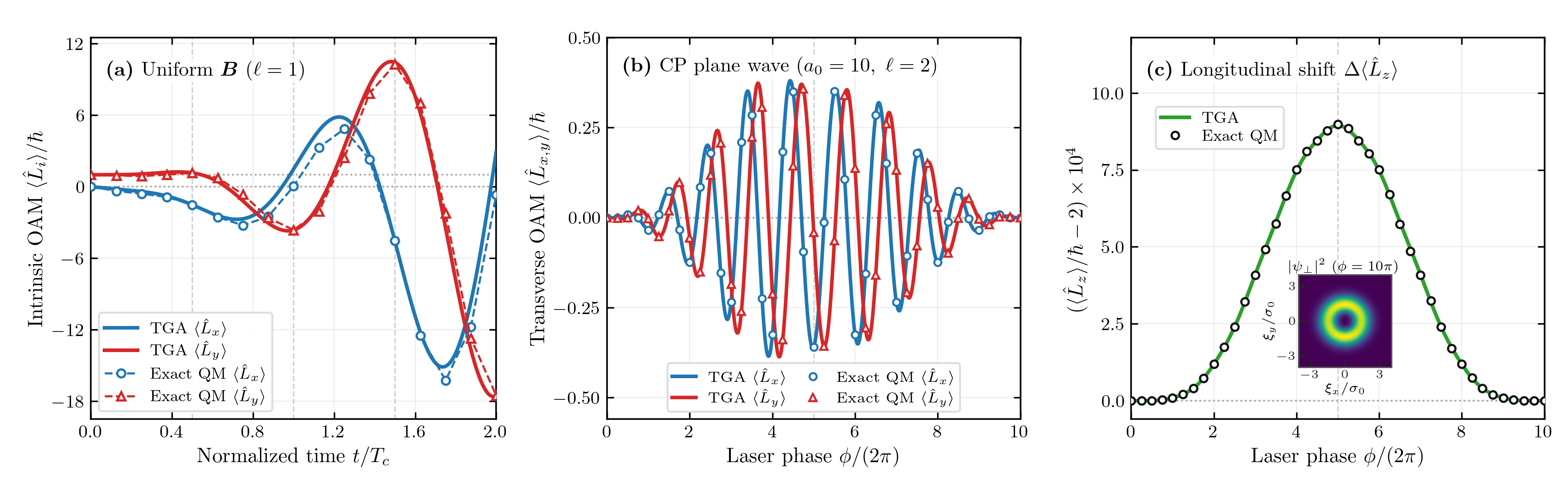}
    \caption{Calibration of the relativistic vortex TGA (solid curves) against exact 3D spinless Salpeter quantum wave-packet solutions (open markers) in two solvable electromagnetic fields. (a) Uniform magnetic field $\vb{B} = B\vb{e}_z$ ($B = 4\times 10^6\,\mathrm{T}$) in the symmetric gauge for an $\ell = 1$ vortex electron ($p_0 = 2\,\mathrm{MeV}/c$ along $+y$, $\sigma_0 = 30\,\mathrm{pm}$) over two cyclotron periods $t/T_c \in [0, 2]$, comparing TGA against an exact Landau-level expansion~\cite{Lin_2026}. (b, c) Head-on collision of an $\ell = 2$ vortex electron ($p_0 = 5\,\mathrm{MeV}/c$ along $+z$, $\sigma_0 = 5000\,\mathrm{MeV}^{-1} \simeq 0.987\,\mathrm{nm}$) with a counterpropagating 10-cycle CP plane-wave laser pulse ($a_0 = 10$, $\omega = 1.55\,\mathrm{eV}$): (b) transverse OAM components $\langle\hat{L}_{x,y}\rangle/\hbar$ and (c) zoomed longitudinal shift $(\langle\hat{L}_z\rangle/\hbar - 2)\times 10^4$, with the inset showing the exact quantum co-moving transverse probability density $|\psi_\perp|^2 = \int ds\,|\psi|^2$ at peak field ($\phi = 10\pi$).}
    \label{fig:tga_benchmarks}
\end{figure}

This Supplemental Material contains four parts: (i) calibration of the relativistic vortex thawed Gaussian approximation (TGA) against exact 3D quantum wave-packet solutions in a uniform magnetic field and an intense plane-wave laser pulse (Sec.~\ref{sec:S1} and Fig.~\ref{fig:tga_benchmarks}); (ii) the gauge-independent kinetic perturbation equations, the discrete tangent-map derivation of the relativistic Perturbation Boris pusher, and its numerical verification (Sec.~\ref{sec:S2} and Fig.~\ref{fig:boris_verif}); (iii) the gauge-invariant kinetic wavefront reconstruction and azimuthal orbital angular momentum (OAM) mode decomposition used in Figs.~\ref{fig:strobe} and~\ref{fig:oam_spec} of the main text (Sec.~\ref{sec:S3}); and (iv) a cumulative third-order Hamiltonian error analysis that checks the accuracy of the quadratic TGA truncation over the full laser wakefield acceleration stage (Sec.~\ref{sec:S4} and Fig.~\ref{fig:tga_err}). Unless noted otherwise, we use natural units ($\hbar = c = 1$, Heaviside--Lorentz convention) for derivations and restore $\hbar$ and $c$ when reporting SI and PIC results.

\section{Calibration of Relativistic Vortex TGA Against Exact Quantum Solutions}
\label{sec:S1}

To test the relativistic vortex TGA [Eqs.~\eqref{eq:propagated_gaussian}--\eqref{eq:vortex_propagation} of the main text] against exact relativistic quantum mechanics, we compare it with exact 3D wave-packet solutions of the spinless Salpeter equation,
\begin{equation}
    i\partial_t\psi(\vb{x}, t) = \hat{H}(t)\psi(\vb{x}, t),
    \qquad
    \hat{H}(t) = \sqrt{m^2 + \left[-i\nabla - q\vb{A}(\vb{x}, t)\right]^2},
    \label{eq:S_salpeter_calib}
\end{equation}
in two solvable external fields ($\Phi = 0$): a uniform magnetic field and an intense circularly polarized (CP) plane-wave laser pulse. In both cases, we fix a standard gauge and compute the expectation value of the intrinsic canonical OAM relative to the instantaneous wave-packet center,
\begin{equation}
    \langle\hat{\vb{L}}(t)\rangle = \left\langle\left(\hat{\vb{x}} - \langle\hat{\vb{x}}\rangle\right)\times\left(\hat{\vb{p}} - \langle\hat{\vb{p}}\rangle\right)\right\rangle.
    \label{eq:S_L_can_def}
\end{equation}
We compare this exact quantum expectation value directly with the closed-form TGA expression obtained by replacing $W$ with $R$ in Eq.~\eqref{eq:kinetic_oam} of the main text:
\begin{equation}
    \langle\hat{L}_i(t)\rangle_{\mathrm{TGA}}
    = \frac{1}{2}\epsilon_{ijk}\mathrm{Re}\!\left[(QR^\dagger)_{jk}\right]
    + \frac{|\ell|}{2}\mathrm{Re}\!\left\{\left[(Q\vb{u}_\ell^*)\times(R^*\vb{u}_\ell)\right]_i\right\}.
    \label{eq:S_L_can_tga}
\end{equation}
Comparing $\langle\hat{\vb{L}}(t)\rangle$ in a fixed gauge directly tests both complex matrices $Q(t)$ and $R(t)$ against the full 3D quantum wave function.

\subsection{Uniform Magnetic Field}

We first consider a relativistic vortex electron moving perpendicular 
to a uniform magnetic field $\vb{B} = B\vb{e}_z$ in the symmetric gauge, 
$\vb{A}(\vb{x}) = \frac{1}{2}\vb{B}\times\vb{x} = \frac{B}{2}(-y, x, 0)^T$. 
Because $D_{ij} = \partial_j A_i$ is purely antisymmetric ($D_s = 0$), the initial TGA 
matrices simplify to $Q(0) = \sigma_0 I$ and $R(0) = (i/\sigma_0)I$. At $t = 0$, the wave packet 
is centered at $\vb{X}_0(0) = \vb{0}$ with mean momentum $\vb{P}_0(0) = p_0\vb{e}_y$ and 
topological charge $\ell = 1$ along $+y$ ($\vb{u}_1 = \vb{e}_z + i\vb{e}_x$),
\begin{equation}
    \psi_1(\vb{x}, 0) \propto (z + ix)\exp\!\left(-\frac{\vb{x}^2}{2\sigma_0^2} + i p_0 y\right),
    \label{eq:S_mag_init}
\end{equation}
so its initial intrinsic OAM points along the propagation 
direction, $\langle\hat{\vb{L}}(0)\rangle = \hbar\vb{e}_y$.

In this uniform field, the classical centroid moves along a circular cyclotron orbit in the $(x, y)$ plane with 
constant energy $E_c = \sqrt{m^2 + p_0^2}$, cyclotron frequency $\Omega_c = |q|B/E_c$, 
period $T_c = 2\pi/\Omega_c$, and Larmor radius $R_c = p_0/(|q|B)$. 
For the exact quantum solution, Eq.~\eqref{eq:S_salpeter_calib} separates into Landau-level 
eigenstates in $(x, y)$ and plane waves $e^{ip_z z}$ 
along $z$~\cite{PhysRevA.86.012701,PhysRevLett.119.030401,PhysRevA.95.063812,Lin_2026}. 
Following Ref.~\cite{Lin_2026}, we expand $\psi_1(\vb{x}, 0)$ in this complete basis and 
evolve each mode with its exact relativistic energy $\sqrt{m^2 + p_z^2 + (2n + 1)|q|B}$ (where $n$ is the Landau-level index) 
to obtain the exact 3D wave packet $\psi_1(\vb{x}, t)$ without any semiclassical approximation. 
To ensure fast convergence of the Landau-level sum while testing the TGA in a strong field, 
we choose $B = 4\times 10^6\,\mathrm{T}$, $p_0 = 2\,\mathrm{MeV}/c$ ($\gamma_0 \simeq 4.04$), 
and $\sigma_0 = 30\,\mathrm{pm}$. Even in this strong field, the cyclotron radius $R_c \simeq 1.67\,\mathrm{nm}$ 
is much larger than the magnetic length $\ell_B = 1/\sqrt{|q|B} \simeq 0.013\,\mathrm{nm}$, and the 
momentum spread $\Delta p \sim 1/\sigma_0 \simeq 6.6\,\mathrm{keV}/c$ satisfies $\Delta p \ll m < p_0$.

Figure~\ref{fig:tga_benchmarks}(a) compares the TGA result~\eqref{eq:S_L_can_tga} with the exact 
Landau-level solution over two cyclotron periods, $t \in [0, 2T_c]$. Because parts of the wave packet 
with different momenta have slightly different relativistic energies and cyclotron frequencies ($\Omega_c \propto 1/E$), 
the packet gradually shears along the cyclotron orbit, driving growing oscillations in $\langle\hat{L}_x\rangle$ 
and $\langle\hat{L}_y\rangle$ up to $\sim 17\hbar$. Across both periods, the TGA agrees well with the exact 
quantum solution, reproducing both the phase and the amplitude evolution of the OAM oscillations.

\subsection{Intense Circularly Polarized Plane-Wave Pulse}

As a second test in a strong, time-dependent field, we consider the head-on collision of an $\ell = 2$ vortex electron moving along $+z$ [$p_0 = 5\,\mathrm{MeV}/c$, $\sigma_0 = 5000\,\mathrm{MeV}^{-1} \simeq 0.987\,\mathrm{nm}$, $\vb{u}_2 = \vb{e}_x + i\vb{e}_y$, $\langle\hat{\vb{L}}(0)\rangle = 2\hbar\vb{e}_z$] with a CP plane-wave laser pulse propagating along $\vb{n}_{\mathrm{pw}} = -\vb{e}_z$. In the radiation gauge ($\Phi = 0$), the vector potential depends only on the laser phase $\phi = \omega(t + z)$:
\begin{equation}
    \vb{A}(\phi) = \frac{A_0}{\sqrt{2}}\,g(\phi)\left(\vb{e}_x\cos\phi + \vb{e}_y\sin\phi\right),
    \qquad
    g(\phi) =
    \begin{cases}
        \sin^2\!\left(\dfrac{\phi}{2N_{\mathrm{cyc}}}\right), & 0 \le \phi \le 2\pi N_{\mathrm{cyc}}, \\[8pt]
        0, & \text{otherwise},
    \end{cases}
    \label{eq:S_pw_A}
\end{equation}
with $a_0 = |q|A_0/m = 10$, $\omega = 1.55\,\mathrm{eV}$, and $N_{\mathrm{cyc}} = 10$. Because $\vb{A}(\phi)$ vanishes outside $\phi \in [0, 2\pi N_{\mathrm{cyc}}]$ and does not depend on $(x, y)$, $\langle\hat{L}_z\rangle$ equals the kinetic component $\langle\hat{L}_{\mathrm{kin},z}\rangle$ at all phases, and the full vectors $\langle\hat{\vb{L}}\rangle$ and $\langle\hat{\vb{L}}_{\mathrm{kin}}\rangle$ are identical before and after the pulse.

Along the classical trajectory $\vb{X}_0(t)$, light-front momentum conservation gives $\rho_{\mathrm{LF}} = E_c(t) + \Pi_{z0}(t) = \sqrt{m^2 + p_0^2} + p_0 = \mathrm{const}$. In terms of the centroid laser phase $\phi_0(t) = \omega[t + Z_0(t)]$, the exact classical energy and kinetic momentum are
\begin{equation}
    E_c(\phi_0) = E_c(0) + \alpha_{\mathrm{pw}}(\phi_0),
    \quad
    \vb*{\Pi}_0(\phi_0) = p_0\vb{e}_z - q\vb{A}(\phi_0) + \alpha_{\mathrm{pw}}(\phi_0)\vb{n}_{\mathrm{pw}},
    \quad
    \alpha_{\mathrm{pw}}(\phi_0) = \frac{q^2\vb{A}^2(\phi_0)}{2\rho_{\mathrm{LF}}},
    \label{eq:S_pw_class}
\end{equation}
with $dt/d\phi_0 = E_c(\phi_0)/(\omega\rho_{\mathrm{LF}})$. Integrating Eq.~\eqref{eq:matrixQR} of the main text over $\phi_0 \in [0, 20\pi]$ gives $Q(\phi_0)$, $R(\phi_0)$, and the TGA OAM curves~\eqref{eq:S_L_can_tga}.

To obtain the exact 3D quantum solution without paraxial or quadratic approximations, we use translational symmetry in $(x, y)$: the transverse canonical momentum operators $(\hat{p}_x, \hat{p}_y)$ commute with $\hat{H}(t)$ and are conserved. We transform to the mixed representation $(\vb{p}_\perp, s)$, with $s = z - Z_0(t)$, and factor out the classical centroid phase as
\begin{equation}
    \tilde{\psi}(\vb{p}_\perp, z, t) = \exp\!\left[-i\vb{p}_\perp\cdot\vb{X}_{0,\perp}(t) + i P_{z0}(t)s + i S_c(t)\right]\eta(\vb{p}_\perp, s, t),
    \label{eq:S_pw_ansatz}
\end{equation}
where $P_{z0}(t) = \Pi_{z0}(t)$ because $A_z = 0$. Substituting Eq.~\eqref{eq:S_pw_ansatz} into the 3D spinless Salpeter equation~\eqref{eq:S_salpeter_calib} decouples it into independent 1D equations in $s$ for each $\vb{p}_\perp = (p_x, p_y)$:
\begin{equation}
    i\frac{\partial\eta}{\partial\phi_0} = \frac{dt}{d\phi_0}\left[\sqrt{V(\vb{p}_\perp, \phi_0 + \omega s) + \left(P_{z0} - i\partial_s\right)^2} - v_{z0}(-i\partial_s) - E_c - \vb{v}_{0,\perp}\cdot\vb{p}_\perp + \dot{P}_{z0}s\right]\eta,
    \label{eq:S_pw_exact1d}
\end{equation}
with $V(\vb{p}_\perp, \phi) = m^2 + [\vb{p}_\perp - q\vb{A}(\phi)]^2$ and $\vb{v}_0 = \vb*{\Pi}_0/E_c$. Because the co-moving envelope $\eta(\vb{p}_\perp, s, t)$ remains localized near $s = 0$ and $\vb{p}_\perp = \vb{0}$, we discretize $s \in [-6.5\sigma_0, 6.5\sigma_0]$ on a periodic Fourier grid ($N_s = 24$) and $\vb{p}_\perp \in [-7.5/\sigma_0, 7.5/\sigma_0]^2$ ($38\times 38$ modes). At each phase step ($\Delta\phi_0 = 20\pi/400$), we evaluate the nonlocal square-root operator in Eq.~\eqref{eq:S_pw_exact1d} at the midpoint phase by Hermitian matrix diagonalization and advance $\eta$ with a unitary exponential propagator, preserving the 3D norm $\|\eta\|_{L^2}^2 = 1$ to within $10^{-12}$.

Figures~\ref{fig:tga_benchmarks}(b) and \ref{fig:tga_benchmarks}(c) compare the TGA results with this exact 3D quantum calculation. Inside the intense laser pulse ($a_0 = 10$), transverse quiver motion couples to the finite longitudinal width of the wave packet and drives oscillating transverse OAM components up to $|\langle\hat{L}_{x,y}\rangle| \simeq 0.45\hbar$ [Fig.~\ref{fig:tga_benchmarks}(b)]. It also produces a small reversible shift in the longitudinal component, $\Delta\langle\hat{L}_z\rangle = \langle\hat{L}_z\rangle - 2\hbar$, peaking at $+9.0\times 10^{-4}\hbar$ at $\phi = 10\pi$ [Fig.~\ref{fig:tga_benchmarks}(c)]. At the same time, the co-moving transverse vortex ring $|\psi_\perp|^2 = \int ds\,|\psi|^2$ remains intact without distortion [inset of Fig.~\ref{fig:tga_benchmarks}(c)]. Across all 10 laser cycles, the TGA curves agree with the exact 3D quantum solution to within $\max|\langle\hat{L}_{x,y}\rangle_{\mathrm{QM}} - \langle\hat{L}_{x,y}\rangle_{\mathrm{TGA}}| = 3.9\times 10^{-4}\hbar$ and $\max|\langle\hat{L}_z\rangle_{\mathrm{QM}} - \langle\hat{L}_z\rangle_{\mathrm{TGA}}| = 1.0\times 10^{-5}\hbar$. After the pulse passes ($\phi = 20\pi$), all three OAM components return to $(0, 0, 2\hbar)$, consistent with exact Volkov wave-packet theory~\cite{PhysRevA.86.062102,PhysRevA.110.052207,jyhl-5wl5}.

\section{Discrete Tangent-Map Derivation and Verification of the Perturbation Boris Pusher}
\label{sec:S2}

\subsection{Gauge-Independent Kinetic Perturbation Equations}

In canonical variables $\vb{\Gamma}_0(t) = (\vb{X}_0, \vb{P}_0)^T$, the TGA matrices $(Q, R)$ follow the linearized Hamilton equations [Eq.~\eqref{eq:matrixQR} of the main text], which require second derivatives of the potentials $(\Phi, \vb{A})$. However, standard electromagnetic PIC codes such as $\lambda\mathrm{PIC}$~\cite{GENG2027110474} evolve the fields $(\vb{E}, \vb{B})$ directly on a staggered Yee grid and push classical particles in kinetic phase space $(\vb{X}_0, \vb*{\Pi}_0)$.

To write the TGA directly in terms of PIC fields without gauge potentials, we relate a first-order canonical momentum perturbation $\delta\vb{p}$ around the centroid to the kinetic momentum perturbation $\delta\vb*{\pi}$ using $\vb*{\pi} = \vb{p} - q\vb{A}(\vb{x}, t)$:
\begin{equation}
    \delta\vb*{\pi} = \delta\vb{p} - q D(t)\,\delta\vb{x},
    \qquad
    D_{ij}(t) = \partial_j A_i(\vb{X}_0(t), t).
    \label{eq:S_dpi_def}
\end{equation}
Placing three independent complex perturbation vectors as the columns of $Q$ and $R$ leads to the kinetic momentum perturbation matrix $W(t) = R(t) - q D(t) Q(t)$ defined in the main text. The classical relativistic centroid obeys
\begin{equation}
    \dot{\vb{X}}_0 = \vb{v}_0(\vb*{\Pi}_0) = \frac{\vb*{\Pi}_0}{E_c},
    \qquad
    \dot{\vb*{\Pi}}_0 = q\left(\vb{E} + \vb{v}_0\times\vb{B}\right),
    \qquad
    E_c(\vb*{\Pi}_0) = \sqrt{m^2 + \vb*{\Pi}_0^2}.
    \label{eq:S_lorentz_centroid}
\end{equation}
Taking the first variation $(\delta\vb{x}, \delta\vb*{\pi})$ of Eq.~\eqref{eq:S_lorentz_centroid} with respect to the particle phase-space coordinates at fixed external fields gives
\begin{equation}
    \delta\dot{\vb{x}} = G(\vb*{\Pi}_0)\,\delta\vb*{\pi},
    \qquad
    \delta\dot{\vb*{\pi}} = q\left(\delta\vb{E} + \delta\vb{v}_0\times\vb{B} + \vb{v}_0\times\delta\vb{B}\right),
    \label{eq:S_lorentz_var}
\end{equation}
where $G(\vb*{\Pi}_0) = \partial\vb{v}_0/\partial\vb*{\Pi}_0 = (I - \vb{v}_0\vb{v}_0^T)/E_c$ is the inverse relativistic mass tensor, $\delta\vb{E} = D_E\delta\vb{x}$ with $(D_E)_{ij} = \partial_j E_i(\vb{X}_0, t)$, and $\delta\vb{B} = D_B\delta\vb{x}$ with $(D_B)_{ij} = \partial_j B_i(\vb{X}_0, t)$. Using the antisymmetric cross-product matrix $[\vb{a}]_\times$ defined by $[\vb{a}]_\times\vb{b} = \vb{a}\times\vb{b}$, we rewrite Eq.~\eqref{eq:S_lorentz_var} as the closed, gauge-independent continuous equations for $(Q, W)$:
\begin{equation}
    \dot{Q} = G(\vb*{\Pi}_0)\,W,
    \qquad
    \dot{W} = q\left(D_E + [\vb{v}_0]_\times D_B\right)Q - q[\vb{B}]_\times G(\vb*{\Pi}_0)\,W.
    \label{eq:S_QW_ode}
\end{equation}
Equivalently, differentiating $W = R - qDQ$ with Eq.~\eqref{eq:matrixQR} of the main text and using $\vb{E} = -\nabla\Phi - \partial_t\vb{A}$ and $\vb{B} = \nabla\times\vb{A}$ yields Eq.~\eqref{eq:S_QW_ode} directly, as all second derivatives of $(\Phi, \vb{A})$ cancel. In addition, substituting the initial conditions $Q(0) = \sigma_0 I$ and $R(0) = (i\hbar/\sigma_0)I + q\sigma_0 D_{0,s}$ (with $\hbar$ restored) into $W(0) = R(0) - q D(0) Q(0)$ cancels the symmetric gauge part $D_{0,s}$ and leaves only the antisymmetric magnetic part $D_{0,a} = \frac{1}{2}[\vb{B}(\vb{X}_0(0), 0)]_\times$:
\begin{equation}
    Q(0) = \sigma_0 I,
    \qquad
    W(0) = \frac{i\hbar}{\sigma_0}I - \frac{q\sigma_0}{2}\left[\vb{B}(\vb{X}_0(0), 0)\right]_\times.
    \label{eq:S_QW_init}
\end{equation}
Both the initial conditions~\eqref{eq:S_QW_init} and the evolution equations~\eqref{eq:S_QW_ode}, as well as the kinetic OAM expectation value [Eq.~\eqref{eq:kinetic_oam} of the main text] and the Fock--Schwinger kinetic wave function~\eqref{eq:S_psi_kin} in Sec.~\ref{sec:S3}, depend only on $(\vb{E}, \vb{B})$ and $(\nabla\vb{E}, \nabla\vb{B})$.

\subsection{Exact Discrete Jacobian of the Relativistic Drift--Kick--Drift Boris Map}

To advance $(\vb{X}_0, \vb*{\Pi}_0, Q, W)$ together at the same integer time steps $t_n = n\Delta t$ in $\lambda\mathrm{PIC}$, we use a time-symmetric drift--kick--drift relativistic Boris pusher~\cite{boris1970relativistic} for the centroid, $\vb{\Gamma}_{\mathrm{kin}}^{n+1} = \mathcal{F}_n(\vb{\Gamma}_{\mathrm{kin}}^n)$ with $\vb{\Gamma}_{\mathrm{kin}}^n = (\vb{X}_0^n, \vb*{\Pi}_0^n)^T$. The matrices $(Q^n, W^n)$ are then updated by the exact discrete tangent map (Jacobian) $D\mathcal{F}_n(\vb{\Gamma}_{\mathrm{kin}}^n)$ obtained by differentiating each substep of $\mathcal{F}_n$. Defining the half-step $h = \Delta t / 2$, $a = qh$, and midpoint time $t_{n+1/2} = t_n + h$, each full step consists of four stages (with $c$ restored explicitly for direct use in SI and PIC units, where $E_c = \gamma m c^2$ and $\gamma = \sqrt{1 + |\vb*{\Pi}|^2/(mc)^2}$):

\begin{enumerate}
    \item \emph{First half-step drift:} Keeping $\vb*{\Pi}_0^n$ and $W^n$ fixed, drift the centroid and the coordinate perturbation matrix to the spatial midpoint:
    \begin{equation}
        \vb{X}_m = \vb{X}_0^n + h\,\vb{v}_0(\vb*{\Pi}_0^n),
        \qquad
        Q_m = Q^n + h\,G(\vb*{\Pi}_0^n)\,W^n,
        \label{eq:S_boris_drift1}
    \end{equation}
    where $\vb{v}_0(\vb*{\Pi}) = \vb*{\Pi}/(\gamma m)$ and $G(\vb*{\Pi}) = (\gamma m)^{-1}(I - \vb{v}_0\vb{v}_0^T/c^2)$.

    \item \emph{Midpoint field and gradient interpolation:} At $(\vb{X}_m, t_{n+1/2})$, interpolate the local PIC fields and their first-order spatial derivatives:
    \begin{equation}
        \begin{aligned}
            \vb{E}_m &= \vb{E}(\vb{X}_m, t_{n+1/2}), &\qquad
            (D_{E,m})_{ij} &= \partial_j E_i(\vb{X}_m, t_{n+1/2}), \\
            \vb{B}_m &= \vb{B}(\vb{X}_m, t_{n+1/2}), &\qquad
            (D_{B,m})_{ij} &= \partial_j B_i(\vb{X}_m, t_{n+1/2}).
        \end{aligned}
        \label{eq:S_boris_interp}
    \end{equation}

    \item \emph{Relativistic Boris kick and tangent map:} Keep $\vb{X}_m$ and $Q_m$ fixed throughout the kick:
    \begin{itemize}
        \item[(a)] \emph{First half electric kick:}
        \begin{equation}
            \vb*{\Pi}^- = \vb*{\Pi}_0^n + a\vb{E}_m,
            \qquad
            W^- = W^n + a D_{E,m} Q_m.
            \label{eq:S_boris_ekick1}
        \end{equation}
        \item[(b)] \emph{Magnetic rotation:} Define $\gamma^- = \sqrt{1 + |\vb*{\Pi}^-|^2/(mc)^2}$ and the Boris rotation vector $\vb*{\tau} = a\vb{B}_m/(\gamma^- m)$. Because $\vb*{\tau}$ depends on both $\vb{X}_m$ (through $\vb{B}_m$) and $\vb*{\Pi}^-$ (through $\gamma^-$), its discrete perturbation matrix $W_\tau$ has two terms:
        \begin{equation}
            W_\tau = \frac{a}{\gamma^- m} D_{B,m} Q_m - \frac{a}{(\gamma^- m)^3 c^2}\,\vb{B}_m(\vb*{\Pi}^-)^T W^-.
            \label{eq:S_boris_Wtau}
        \end{equation}
        Importantly, the second term in Eq.~\eqref{eq:S_boris_Wtau} comes from the variation of $1/\gamma^-$ and captures relativistic cyclotron-frequency dispersion across the packet momentum spread even in a uniform magnetic field ($D_{B,m} = 0$). Differentiating the two-stage Boris rotation $\vb*{\Pi}' = \vb*{\Pi}^- + \vb*{\Pi}^-\times\vb*{\tau}$ and $\vb*{\Pi}^+ = \vb*{\Pi}^- + \vb*{\Pi}'\times\vb{s}$, where $\vb{s} = 2\vb*{\tau}/(1 + |\vb*{\tau}|^2)$ has Jacobian $J_s = \partial\vb{s}/\partial\vb*{\tau} = [2I - 4\vb*{\tau}\vb*{\tau}^T/(1 + |\vb*{\tau}|^2)]/(1 + |\vb*{\tau}|^2)$, gives
        \begin{align}
            W' &= \left(I - [\vb*{\tau}]_\times\right)W^- + [\vb*{\Pi}^-]_\times W_\tau, \notag\\
            W^+ &= W^- - [\vb{s}]_\times W' + [\vb*{\Pi}']_\times J_s W_\tau.
            \label{eq:S_boris_Wplus}
        \end{align}
        \item[(c)] \emph{Second half electric kick:}
        \begin{equation}
            \vb*{\Pi}_0^{n+1} = \vb*{\Pi}^+ + a\vb{E}_m,
            \qquad
            W^{n+1} = W^+ + a D_{E,m} Q_m.
            \label{eq:S_boris_ekick2}
        \end{equation}
    \end{itemize}

    \item \emph{Second half-step drift:} Using the updated momentum $\vb*{\Pi}_0^{n+1}$ and matrix $W^{n+1}$, complete the step:
    \begin{equation}
        \vb{X}_0^{n+1} = \vb{X}_m + h\,\vb{v}_0(\vb*{\Pi}_0^{n+1}),
        \qquad
        Q^{n+1} = Q_m + h\,G(\vb*{\Pi}_0^{n+1})\,W^{n+1}.
        \label{eq:S_boris_drift2}
    \end{equation}
\end{enumerate}

In field-free space ($\vb{E}_m = \vb{B}_m = \vb{0}$, $D_{E,m} = D_{B,m} = 0$), Eqs.~\eqref{eq:S_boris_drift1}--\eqref{eq:S_boris_drift2} reduce exactly to free relativistic wave-packet spreading, $W^{n+1} = W^n$ and $Q^{n+1} = Q^n + \Delta t\,G(\vb*{\Pi}_0^n)W^n$. Because the map is time-symmetric and is the exact tangent map of the second-order Boris scheme, the Perturbation Boris pusher achieves global second-order accuracy $\mathcal{O}(\Delta t^2)$ without requiring implicit iterative solvers.

\subsection{Numerical Verification in a Uniform Magnetic Field}

To test the discrete map~\eqref{eq:S_boris_drift1}--\eqref{eq:S_boris_drift2}, we simulate an $\ell = 4$ vortex electron with width $\sigma_0 = 1.0\,\mathrm{nm}$ and initial kinetic momentum $\vb*{\Pi}_0(0) = p_0\vb{e}_y$ ($p_0 = 2.0\,\mathrm{MeV}/c$, $\gamma_0 \simeq 4.04$) in a uniform magnetic field $\vb{B} = B_0\vb{e}_z$ ($B_0 = 500\,\mathrm{T}$) over two relativistic cyclotron periods, $t \in [0, 2T_c]$ ($T_c \simeq 288.6\,\mathrm{fs}$, Larmor radius $R_c \simeq 13.34\,\mu\mathrm{m} \gg \sigma_0$). Choosing $\vb{u}_4 = \vb{e}_z + i\vb{e}_x$ sets the initial OAM to $\langle\hat{L}_{\mathrm{kin},x}(0)\rangle = 0$ and $\langle\hat{L}_{\mathrm{kin},y}(0)\rangle = 4\hbar$, and $(Q(0), W(0))$ follow Eq.~\eqref{eq:S_QW_init}. This test directly checks the relativistic energy-variation term in Eq.~\eqref{eq:S_boris_Wtau}: because $D_E = D_B = 0$ in a uniform magnetic field, dropping the $\delta(1/\gamma^-)$ term would miss relativistic shear along the cyclotron orbit and produce incorrect OAM evolution.

\begin{figure}[tbp]
    \centering
    \includegraphics[width=0.88\textwidth]{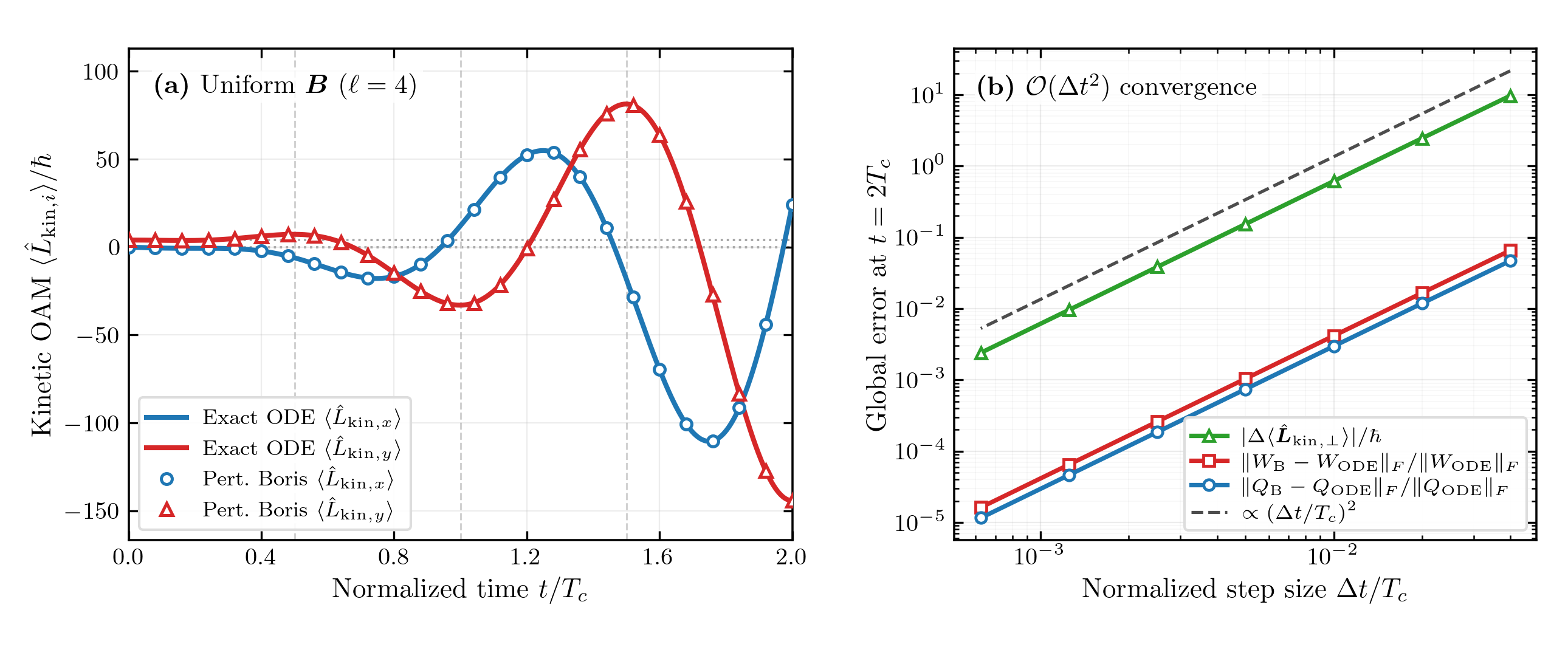}
    \caption{Verification of the discrete relativistic Perturbation Boris pusher [Eqs.~\eqref{eq:S_boris_drift1}--\eqref{eq:S_boris_drift2}] against high-precision continuous ODE integration of Eq.~\eqref{eq:S_QW_ode} (DOP853, relative tolerance $10^{-12}$) for an $\ell = 4$ vortex electron in a uniform magnetic field ($B_0 = 500\,\mathrm{T}$ along $+z$, $p_0 = 2.0\,\mathrm{MeV}/c$ along $+y$, $\sigma_0 = 1.0\,\mathrm{nm}$, cyclotron period $T_c \simeq 288.6\,\mathrm{fs}$). (a) Time evolution of the transverse kinetic OAM expectation values $\langle\hat{L}_{\mathrm{kin},x}\rangle/\hbar$ and $\langle\hat{L}_{\mathrm{kin},y}\rangle/\hbar$ over $t \in [0, 2T_c]$, comparing continuous ODE solutions (solid lines) with the Perturbation Boris pusher at $\Delta t = T_c/150$ (open markers, plotted every 12 steps). (b) Global numerical errors at $t = 2T_c$ versus normalized step size $\Delta t / T_c \in [1/1600, 1/25]$ for $|\Delta\langle\hat{\vb{L}}_{\mathrm{kin},\perp}\rangle|/\hbar$ and the relative Frobenius matrix errors of $W$ and $Q$, confirming exact $\mathcal{O}(\Delta t^2)$ convergence.}
    \label{fig:boris_verif}
\end{figure}

Figure~\ref{fig:boris_verif}(a) compares the expectation values $\langle\hat{L}_{\mathrm{kin},x}(t)\rangle$ and $\langle\hat{L}_{\mathrm{kin},y}(t)\rangle$ [computed from $(Q, W)$ using Eq.~\eqref{eq:kinetic_oam} of the main text] from the discrete Perturbation Boris pusher ($\Delta t = T_c/150$) against a high-precision continuous ODE solution of Eq.~\eqref{eq:S_QW_ode} obtained with an eighth-order Runge--Kutta solver (DOP853, relative tolerance $10^{-12}$). Over two cyclotron periods, relativistic velocity dispersion shears the $\ell = 4$ packet and drives $\langle\hat{L}_{\mathrm{kin},x}\rangle$ and $\langle\hat{L}_{\mathrm{kin},y}\rangle$ to $\sim +80\hbar$ and $-144\hbar$. Throughout the evolution, the discrete Perturbation Boris results lie directly on the continuous ODE curves, with a maximum difference of $0.27\hbar$ ($< 0.2\%$ of the peak value). Scanning the step size from $\Delta t = T_c/25$ down to $T_c/1600$ at $t = 2T_c$ [Fig.~\ref{fig:boris_verif}(b)] gives a fitted log--log slope of $2.000$ for $|\Delta\langle\hat{\vb{L}}_{\mathrm{kin},\perp}\rangle|$, $\|W_{\mathrm{B}} - W_{\mathrm{ODE}}\|_F/\|W_{\mathrm{ODE}}\|_F$, and $\|Q_{\mathrm{B}} - Q_{\mathrm{ODE}}\|_F/\|Q_{\mathrm{ODE}}\|_F$, confirming second-order convergence. In our 3D LWFA PIC simulations ($\Delta t_{\mathrm{PIC}} \approx 0.09\,\mathrm{fs}$, while betatron periods exceed $100\,\mathrm{fs}$), 
the time step satisfies $\Delta t / T_\beta < 10^{-3}$, so the discrete time-stepping error remains below $10^{-5}$.

\section{Gauge-Invariant Wavefront Reconstruction and Azimuthal Kinetic OAM Decomposition}
\label{sec:S3}

\subsection{Local Co-Moving Fock--Schwinger Gauge Wavefront}

In the temporal gauge ($\Phi = 0$, $\partial_t \vb{A} = -\vb{E}$) used in the PIC simulation, the phase of the propagated wave function $\psi_\ell(\vb{x}, t)$ contains gauge-dependent terms. To display the physical wavefront structure without gauge artifacts, we transform at each time $t$ to the local Fock--Schwinger (radial) gauge centered at the classical centroid $\vb{X}_0(t)$, defined by $\vb*\xi \cdot \vb{A}_{\mathrm{FS}}(\vb{X}_0 + \vb*\xi, t) = 0$ with $\vb*\xi = \vb{x} - \vb{X}_0(t)$:
\begin{equation}
    \Lambda_{\mathrm{FS}}(\vb{x}, t) = -\int_0^1 \vb{A}(\vb{X}_0 + s\vb*\xi, t)\cdot \vb*\xi\,ds,
    \qquad
    \psi_\ell^{(\mathrm{FS})} = e^{iq\Lambda_{\mathrm{FS}}}\psi_\ell.
    \label{eq:S_FS_transform}
\end{equation}
Within the narrow-packet TGA expansion $\vb{A}(\vb{X}_0 + s\vb*\xi, t) \simeq \vb{A}(\vb{X}_0, t) + s D(t)\vb*\xi$ [where $D_{ij}(t) = \partial_j A_i|_{\vb{X}_0}$], the antisymmetric magnetic part $D_a = \frac{1}{2}(D - D^T)$ drops out of $\vb*\xi^T D \vb*\xi$, leaving $\Lambda_{\mathrm{FS}} \simeq -\vb{A}(\vb{X}_0, t)\cdot\vb*\xi - \frac{1}{2}\vb*\xi^T D_s(t)\vb*\xi$. Substituting $C(t) = R(t)Q^{-1}(t) = W(t)Q^{-1}(t) + qD(t)$ and $\vb{P}_0(t) = \vb*{\Pi}_0(t) + q\vb{A}(\vb{X}_0, t)$ into Eq.~\eqref{eq:propagated_gaussian} of the main text cancels all pure-gauge terms:
\begin{equation}
    \psi_0^{(\mathrm{FS})}(\vb{x}, t) \propto \exp\!\left\{i\left[\frac{1}{2}\vb*\xi^T W(t)Q^{-1}(t)\vb*\xi + \vb*{\Pi}_0(t)\cdot\vb*\xi + S_c(t)\right]\right\}.
    \label{eq:S_psi0_FS}
\end{equation}
Because the vortex factor $\mathcal{P}_\ell(\vb{g}^T\vb*\xi, J)$ depends only on $(Q, \vb{u}_\ell)$ and is unchanged by the scalar gauge phase, removing the centroid plane-wave phase $\exp[i(\vb*{\Pi}_0\cdot\vb*\xi + S_c)]$ gives the strictly gauge-invariant kinetic envelope
\begin{equation}
    \tilde{\psi}_{\ell,\mathrm{kin}}(\vb*\xi, t) \propto \mathcal{P}_\ell(\vb{g}^T\vb*\xi, J)\exp\!\left[\frac{i}{2}\vb*\xi^T W(t)Q^{-1}(t)\vb*\xi\right].
    \label{eq:S_psi_kin}
\end{equation}
Here, the imaginary quadratic part $\mathrm{Im}(WQ^{-1}) = (QQ^\dagger)^{-1}$ sets the Gaussian envelope width, while the real symmetric part $\mathrm{Re}[\mathrm{Sym}(WQ^{-1})]$ gives the physical focusing and defocusing wavefront curvature shown in Figs.~\ref{fig:strobe}(b)--\ref{fig:strobe}(d) of the main text.

\subsection{Gauge-Invariant Azimuthal Kinetic OAM Eigenmodes}

To quantify azimuthal mode mixing around the instantaneous propagation direction $\hat{\vb{n}}(t) = \vb*{\Pi}_0(t)/|\vb*{\Pi}_0(t)|$, we define local cylindrical coordinates $(\rho, \phi, \zeta)$ centered at $\vb{X}_0(t)$ with a right-handed basis $(\hat{\vb{e}}_1, \hat{\vb{e}}_2, \hat{\vb{n}})$. On a circle of fixed $(\rho, \zeta, t)$, the longitudinal kinetic OAM operator is
\begin{equation}
    \hat{L}_{\mathrm{kin},\zeta} = -i\hbar\partial_\phi - q\rho A_\phi(\rho, \phi, \zeta; t).
    \label{eq:S_Lkin_op}
\end{equation}
Ordinary Fourier modes $e^{im\phi}$ are eigenfunctions only of the canonical OAM and give gauge-dependent weights whenever $A_\phi$ depends on $\phi$. Solving $\hat{L}_{\mathrm{kin},\zeta} u_m = \hbar\lambda_m u_m$ under the single-valuedness condition $u_m(\phi + 2\pi) = u_m(\phi)$ gives the normalized eigenfunctions and flux-shifted eigenvalues:
\begin{align}
    u_m(\phi) &= \frac{e^{im\phi}}{\sqrt{2\pi}}\exp\!\left[\frac{iq}{\hbar}\int_0^\phi\!\left(\rho A_\phi(\theta) - \bar{a}\right)d\theta\right], \notag\\
    \bar{a} &= \frac{1}{2\pi}\int_0^{2\pi}\rho A_\phi(\theta)\,d\theta = \frac{\Phi_B(\rho, \zeta, t)}{2\pi}, \qquad
    \lambda_m = m - \frac{q\Phi_B}{2\pi\hbar}, \quad m\in\mathbb{Z},
    \label{eq:S_um}
\end{align}
where $\Phi_B$ is the magnetic flux enclosed by the disk of radius $\rho$. Projecting the wave function onto this basis gives the mode amplitudes and integrated probabilities:
\begin{equation}
    f_m(\rho, \zeta, t) = \int_0^{2\pi} u_m^*(\phi)\,\psi_\ell(\rho, \phi, \zeta; t)\,d\phi,
    \qquad
    P_m(t) = \int_{-\infty}^{\infty}\!d\zeta \int_0^\infty\!\rho\,d\rho\,|f_m(\rho, \zeta, t)|^2,
    \label{eq:S_Pm}
\end{equation}
normalized so that $\sum_m P_m(t) = 1$. Under any gauge transformation $\vb{A}\to\vb{A}+\nabla\chi$ and $\psi_\ell \to e^{iq\chi/\hbar}\psi_\ell$, the $\phi$-dependent phases in $u_m^*$ and $\psi_\ell$ cancel, so $f_m$ changes at most by a $\phi$-independent phase. Therefore, $P_m(t)$, its mean $\mu(t) = \sum_m m P_m(t)$, and its standard 
deviation $\sigma(t) = [\sum_m (m-\mu)^2 P_m(t)]^{1/2}$ (Fig.~\ref{fig:oam_spec} of the main text) are strictly gauge invariant.

\section{Cumulative Third-Order TGA Error Analysis}
\label{sec:S4}

\subsection{Third-Order Co-Moving Fock--Schwinger Hamiltonian}

Although the local scale-separation conditions [Eq.~\eqref{eq:validity} of the main text] are necessary for the TGA, long-time accuracy depends on the cumulative quantum action of the neglected cubic and higher-order Hamiltonian terms. To construct a gauge-invariant error bound, we apply the time-dependent co-moving Fock--Schwinger gauge transformation $\Lambda(\vb{x}, t) = -\int_0^1 \vb{A}(\vb{r}_s, t)\cdot\vb*\xi\,ds + \int_0^t [\Phi(\vb{X}_0, t') - \vb{v}(t')\cdot\vb{A}(\vb{X}_0, t')]\,dt'$, where $\vb{r}_s = \vb{X}_0(t) + s\vb*\xi$ and $\vb{v}(t) = \dot{\vb{X}}_0(t) = \vb*{\Pi}_0(t)/E_c(t)$ with $E_c = \sqrt{m^2 + \vb*{\Pi}_0^2}$. In this gauge, the exact potentials depend only on the physical electromagnetic fields:
\begin{align}
    \vb{A}_{\mathrm{FS}}(\vb*\xi, t) &= \int_0^1 s\,\vb{B}(\vb{r}_s, t)\times\vb*\xi\,ds, \notag\\
    \Phi_{\mathrm{FS}}(\vb*\xi, t) &= -\int_0^1 \left[\vb{E}(\vb{r}_s, t) + (1-s)\,\vb{v}(t)\times\vb{B}(\vb{r}_s, t)\right]\cdot\vb*\xi\,ds.
    \label{eq:S_FS_pot}
\end{align}
Factoring out the classical phase via $\psi_{\mathrm{FS}}(\vb{x}, t) = \exp\{i[\vb*{\Pi}_0(t)\cdot\vb*\xi + S_c(t)]\}\chi(\vb*\xi, t)$ cancels the zeroth- and first-order Hamiltonian terms exactly and yields the exact envelope Schr\"odinger equation
\begin{equation}
    i\partial_t\chi(\vb*\xi, t) = \left[H_{\mathrm{FS}}^{(2)}(t) + \Delta H_{\mathrm{FS}}(t)\right]\chi(\vb*\xi, t) \equiv \mathcal{H}_{\mathrm{FS}}(t)\chi(\vb*\xi, t),
    \label{eq:S_chi_eq}
\end{equation}
where $\chi_{\ell,\mathrm{TGA}}(\vb*\xi, t)$ solves $i\partial_t\chi_{\ell,\mathrm{TGA}} = H_{\mathrm{FS}}^{(2)}(t)\chi_{\ell,\mathrm{TGA}}$ with $\chi_{\ell,\mathrm{TGA}}(0) = \chi_\ell(0)$.

Expanding Eq.~\eqref{eq:S_FS_pot} and the relativistic kinetic operator $\hat{T} = \sqrt{(\vb*{\Pi}_0 + \delta\hat{\vb*\pi})^2 + m^2}$ [with $\delta\hat{\vb*\pi} = \hat{\vb{p}} - q\vb{A}_{\mathrm{FS}}$, $\hat{\vb{p}} = -i\nabla_{\vb*\xi}$, and leading term $\delta\hat{\vb*\pi}^{(1)} = \hat{\vb{p}} - \frac{q}{2}\vb{B}\times\vb*\xi$] to third order while preserving the ordering of noncommuting operators gives the leading remainder $H_{\mathrm{FS}}^{(3)} = H_{\mathrm{kin}}^{(3)} + H_{B\text{-grad}}^{(3)} + H_{\mathrm{field}}^{(3)}$:
\begin{equation}
    H_{\mathrm{FS}}^{(3)}(t) = \frac{1}{6}T_{ijk}\delta\hat{\pi}_i^{(1)}\delta\hat{\pi}_j^{(1)}\delta\hat{\pi}_k^{(1)}
    + \frac{1}{2}K_{i,lm}\!\left(\delta\hat{\pi}_i^{(1)}\xi_l\xi_m + \xi_l\xi_m\delta\hat{\pi}_i^{(1)}\right)
    + \frac{1}{6}F_{ijk}\xi_i\xi_j\xi_k.
    \label{eq:S_H3}
\end{equation}
The three gauge-invariant coefficient tensors, evaluated at $\vb{X}_0(t)$, correspond to three distinct physical effects:
\begin{align}
    T_{ijk} &= -\frac{1}{E_c^2}\left(v_i\delta_{jk} + v_j\delta_{ik} + v_k\delta_{ij} - 3 v_i v_j v_k\right) && \text{(relativistic kinetic dispersion)}, \notag\\
    K_{i,lm} &= \frac{q}{6E_c}(\delta_{ij} - v_i v_j)\left(\epsilon_{jln}\partial_m B_n + \epsilon_{jmn}\partial_l B_n\right) && \text{(magnetic-gradient coupling)}, \notag\\
    F_{ijk} &= -\frac{q}{6}\sum_{\mathrm{perm}(i,j,k)}\partial_j\partial_k\!\left[E_i + (\vb{v}\times\vb{B})_i\right] && \text{(Lorentz-field curvature / Hessian)}.
    \label{eq:S_tensors}
\end{align}

\subsection{Hagedorn Ladder Operators and Normal Ordering}

To compute $\|H_{\mathrm{FS}}^{(3)}(t)\chi_{\ell,\mathrm{TGA}}(t)\|_{L^2}$ analytically without six-dimensional spatial integrals, we define the instantaneous Hagedorn annihilation operators~\cite{hagedorn1998raising} in the co-moving Fock--Schwinger gauge,
\begin{equation}
    \hat{\vb{a}}(t) = -\frac{i}{\sqrt{2}}\left(R_{\mathrm{FS}}^T\vb*\xi - Q^T\hat{\vb{p}}\right),
    \qquad
    R_{\mathrm{FS}}(t) = W(t) + \frac{q}{2}[\vb{B}(t)]_\times Q(t).
    \label{eq:S_hagedorn_a}
\end{equation}
They obey $[\hat{a}_\alpha, \hat{a}_\beta^\dagger] = \delta_{\alpha\beta}$ because of the symplectic identity $Q^\dagger R_{\mathrm{FS}} - R_{\mathrm{FS}}^\dagger Q = 2iI$, and they annihilate the ground-state Gaussian envelope $\chi_{0,\mathrm{TGA}}(t) = \ket{0}_a$. Rotating to the initial vortex basis with the constant unitary matrix $U = [\frac{1}{\sqrt{2}}\vb{u}_\ell,\; \frac{1}{\sqrt{2}}\vb{u}_\ell^*,\; \vb{n}_0]$ defines $\hat{\vb{b}}(t) = U^T\hat{\vb{a}}(t)$ and the rotated matrices $\tilde{Q}(t) = Q(t)U^*$ and $\tilde{W}(t) = W(t)U^*$. Because the quadratic propagator $\hat{U}_2(t,0)$ satisfies the intertwining identity
\begin{equation}
    \hat{U}_2^\dagger(t,0)\,\hat{\vb{b}}(t)\,\hat{U}_2(t,0) = \hat{\vb{b}}(0),
    \qquad
    \hat{U}_2^\dagger(t,0)\,\hat{\vb{b}}^\dagger(t)\,\hat{U}_2(t,0) = \hat{\vb{b}}^\dagger(0),
    \label{eq:S_intertwining}
\end{equation}
the evolved order-$|\ell|$ vortex packet from the generating function [Eq.~\eqref{eq:vortex_propagation} of the main text] equals the single-mode Hagedorn Fock state $\chi_{\ell,\mathrm{TGA}}(t) = \ket{n, 0, 0}_{b(t)}$ with $n = |\ell|$ at all times.

Inverting Eq.~\eqref{eq:S_hagedorn_a} gives the linear phase-space relations
\begin{equation}
    \vb*\xi = \frac{1}{\sqrt{2}}\left(\tilde{Q}^*\hat{\vb{b}} + \tilde{Q}\hat{\vb{b}}^\dagger\right),
    \qquad
    \delta\hat{\vb*\pi}^{(1)} = \frac{1}{\sqrt{2}}\left(\tilde{W}^*\hat{\vb{b}} + \tilde{W}\hat{\vb{b}}^\dagger\right).
    \label{eq:S_xi_pi_b}
\end{equation}
Substituting Eq.~\eqref{eq:S_xi_pi_b} into Eq.~\eqref{eq:S_H3} and writing the result in normal order gives
\begin{equation}
    H_{\mathrm{FS}}^{(3)}(t) = \left(\tilde{\mathcal{A}}_{abc}(t)\,\hat{b}_a^\dagger\hat{b}_b^\dagger\hat{b}_c^\dagger + \tilde{\mathcal{B}}_{ab,c}(t)\,\hat{b}_a^\dagger\hat{b}_b^\dagger\hat{b}_c + \tilde{\mathcal{C}}_a(t)\,\hat{b}_a^\dagger\right) + \mathrm{H.c.},
    \label{eq:S_H3_normal}
\end{equation}
where $\tilde{\mathcal{A}}_{abc}$ is fully symmetric in $(a,b,c)$, $\tilde{\mathcal{B}}_{ab,c}$ is symmetric in $(a,b)$, $\tilde{\mathcal{C}}_a = \sum_{b=1}^3\tilde{\mathcal{B}}_{ab,b}$, and
\begin{align}
    \tilde{\mathcal{A}}_{abc} &= \frac{1}{12\sqrt{2}}\Big[F_{ijk}\tilde{Q}_{ia}\tilde{Q}_{jb}\tilde{Q}_{kc} + T_{ijk}\tilde{W}_{ia}\tilde{W}_{jb}\tilde{W}_{kc} \notag\\
    &\qquad + 2K_{i,lm}\!\left(\tilde{W}_{ia}\tilde{Q}_{lb}\tilde{Q}_{mc} + \tilde{W}_{ib}\tilde{Q}_{lc}\tilde{Q}_{ma} + \tilde{W}_{ic}\tilde{Q}_{la}\tilde{Q}_{mb}\right)\Big], \notag\\
    \tilde{\mathcal{B}}_{ab,c} &= \frac{1}{4\sqrt{2}}\Big[F_{ijk}\tilde{Q}_{ia}\tilde{Q}_{jb}\tilde{Q}_{kc}^* + T_{ijk}\tilde{W}_{ia}\tilde{W}_{jb}\tilde{W}_{kc}^* \notag\\
    &\qquad + 2K_{i,lm}\!\left(\tilde{W}_{ia}\tilde{Q}_{lb}\tilde{Q}_{mc}^* + \tilde{W}_{ib}\tilde{Q}_{la}\tilde{Q}_{mc}^* + \tilde{Q}_{la}\tilde{Q}_{mb}\tilde{W}_{ic}^*\right)\Big].
    \label{eq:S_ABC_tensors}
\end{align}

\subsection{Duhamel Upper Bound and Phase-Coherent First-Order Dyson Amplitude}

Applying Duhamel's formula to the error state $e(t) = \chi_\ell(t) - \chi_{\ell,\mathrm{TGA}}(t)$ under the exact unitary propagator $\hat{U}(T, t)$ gives the nonperturbative $L^2$ upper bound
\begin{align}
    \|\chi_\ell(T) - \chi_{\ell,\mathrm{TGA}}(T)\|_{L^2}
    &\le \int_0^T \|\Delta H_{\mathrm{FS}}(t)\chi_{\ell,\mathrm{TGA}}(t)\|_{L^2}\,dt \notag\\
    &\simeq \eta_{\mathrm{Duhamel}}^{(3)}(T)
    \equiv \frac{1}{\hbar}\int_0^T \sqrt{I_{-3}(t) + I_{-1}(t) + I_{+1}(t) + I_{+3}(t)}\,dt,
    \label{eq:S_duhamel}
\end{align}
where we restore $\hbar$ and split $\|H_{\mathrm{FS}}^{(3)}\ket{n,0,0}_b\|^2$ into four mutually orthogonal excitation-number channels $\Delta N \in \{-3, -1, +1, +3\}$:
\begin{align}
    I_{-3} &= n(n-1)(n-2)|\tilde{\mathcal{A}}_{111}|^2, \notag\\
    I_{-1} &= n|\tilde{\mathcal{C}}_1 + (n-1)\tilde{\mathcal{B}}_{11,1}|^2 + n(n-1)\sum_{p=2}^3|\tilde{\mathcal{B}}_{11,p}|^2, \notag\\
    I_{+1} &= (n+1)|\tilde{\mathcal{C}}_1 + n\tilde{\mathcal{B}}_{11,1}|^2 + \sum_{p=2}^3|\tilde{\mathcal{C}}_p + 2n\tilde{\mathcal{B}}_{1p,1}|^2 + 2n\sum_{p,q=2}^3|\tilde{\mathcal{B}}_{pq,1}|^2, \notag\\
    I_{+3} &= (n+1)(n+2)(n+3)|\tilde{\mathcal{A}}_{111}|^2 + 9(n+1)(n+2)\sum_{p=2}^3|\tilde{\mathcal{A}}_{11p}|^2 \notag\\
    &\qquad + 18(n+1)\sum_{p,q=2}^3|\tilde{\mathcal{A}}_{1pq}|^2 + 6\sum_{p,q,r=2}^3|\tilde{\mathcal{A}}_{pqr}|^2.
    \label{eq:S_channels}
\end{align}
As an independent check, reducing Eq.~\eqref{eq:S_channels} to the 1D cubic operator $\hat{x}^3$ reproduces the exact Hermite--Gauss moments $\langle n|\hat{x}^6|n\rangle = 15/8, 105/8, 375/8, 945/8$ for $n=0,1,2,3$.

Because the triangle inequality in Eq.~\eqref{eq:S_duhamel} ignores oscillatory quantum phase cancellation across betatron cycles, we also compute the phase-coherent first-order Dyson error state in the interaction picture, $e^{(1)}(T) = \hat{U}_2(T,0)[-i\hbar^{-1}\int_0^T H_I^{(3)}(t)\,dt]\chi_\ell(0)$. By the intertwining identity~\eqref{eq:S_intertwining}, all ladder operators in $H_I^{(3)}(t) = \hat{U}_2^\dagger(t,0)H_{\mathrm{FS}}^{(3)}(t)\hat{U}_2(t,0)$ become time-independent initial operators $\hat{\vb{b}}(0)$ and $\hat{\vb{b}}^\dagger(0)$, so time integration acts directly on the complex tensors:
\begin{equation}
    \bar{\mathcal{A}}_{abc}(T) = \frac{1}{\hbar}\int_0^T \tilde{\mathcal{A}}_{abc}(t)\,dt,
    \qquad
    \bar{\mathcal{B}}_{ab,c}(T) = \frac{1}{\hbar}\int_0^T \tilde{\mathcal{B}}_{ab,c}(t)\,dt,
    \qquad
    \bar{\mathcal{C}}_a(T) = \sum_{b=1}^3 \bar{\mathcal{B}}_{ab,b}(T).
    \label{eq:S_time_int_tensors}
\end{equation}
Evaluating the same four-channel norm~\eqref{eq:S_channels} on $(\bar{\mathcal{A}}, \bar{\mathcal{B}}, \bar{\mathcal{C}})$ gives the first-order Dyson amplitude $\eta_{\mathrm{Dyson}}^{(1)}(T) \equiv \|e^{(1)}(T)\|_{L^2} = [\bar{I}_{-3} + \bar{I}_{-1} + \bar{I}_{+1} + \bar{I}_{+3}]^{1/2} \le \eta_{\mathrm{Duhamel}}^{(3)}(T)$. Moreover, because $H_{\mathrm{FS}}^{(3)}$ changes excitation parity ($\Delta N \in \{\pm 1, \pm 3\}$), $e^{(1)}(T)$ is strictly orthogonal to $\chi_{\ell,\mathrm{TGA}}(T)$, $\braket{\chi_{\ell,\mathrm{TGA}}(T)}{e^{(1)}(T)} = 0$. By unitarity, the leading quantum state fidelity loss is therefore of second order,
\begin{equation}
    1 - \left|\braket{\chi_{\ell,\mathrm{TGA}}(T)}{\chi_\ell(T)}\right|^2 = \left[\eta_{\mathrm{Dyson}}^{(1)}(T)\right]^2 + \mathcal{O}(\eta^4),
    \label{eq:S_fidelity}
\end{equation}
while the leading $n^3$ growth in Eq.~\eqref{eq:S_channels} gives the asymptotic topological-charge scaling $\eta \propto (|\ell| + 1)^{3/2}$.

\subsection{Benchmark 3D PIC Verification}

\begin{figure}[tbp]
    \centering
    \includegraphics[width=0.98\textwidth]{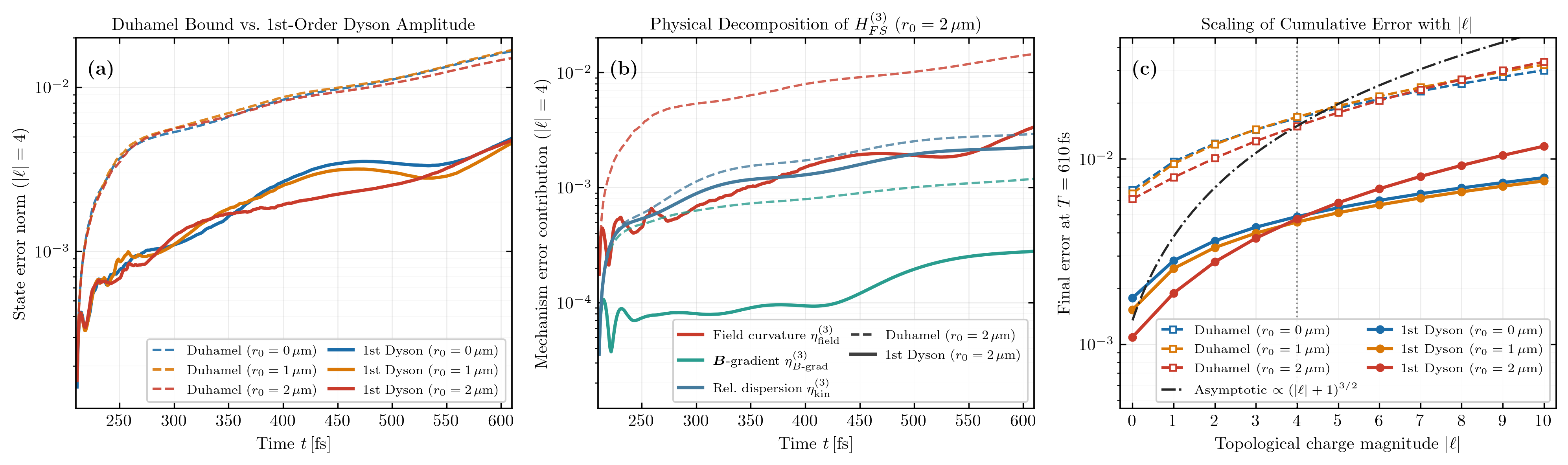}
    \caption{Post-processing verification of the cumulative third-order TGA truncation error for the benchmark 3D CP-LWFA case ($n_e/n_c = 0.002$, $a_0 = 2.0$, $\xi_{\mathrm{rel}} = 0.55$, $p_c = 500\,\mathrm{keV}/c$). (a) Time evolution of the nonperturbative Duhamel upper bound $\eta_{\mathrm{Duhamel}}^{(3)}(t)$ (dashed) and phase-coherent first-order Dyson amplitude $\eta_{\mathrm{Dyson}}^{(1)}(t)$ (solid) for $|\ell| = 4$ at $r_0 = 0, 1, 2\,\mu\mathrm{m}$. (b) Breakdown of $H_{\mathrm{FS}}^{(3)}$ at $r_0 = 2\,\mu\mathrm{m}$ into external Lorentz-field curvature ($\eta_{\mathrm{field}}^{(3)}$), relativistic kinetic dispersion ($\eta_{\mathrm{kin}}^{(3)}$), and magnetic-gradient coupling ($\eta_{B\text{-grad}}^{(3)}$). (c) Final cumulative errors at $T = 610\,\mathrm{fs}$ versus topological charge $|\ell| \in [0, 10]$ compared with the theoretical asymptotic scaling $\propto (|\ell| + 1)^{3/2}$ (dash-dotted).}
    \label{fig:tga_err}
\end{figure}

We evaluate Eqs.~\eqref{eq:S_duhamel}--\eqref{eq:S_fidelity} directly along the benchmark 3D PIC trajectories of Figs.~\ref{fig:strobe} and~\ref{fig:oam_spec} of the main text ($n_e/n_c = 0.002$, $a_0 = 2.0$, $\xi_{\mathrm{rel}} = 0.55$, $p_c = 500\,\mathrm{keV}/c$, $t = 210 \to 610\,\mathrm{fs}$), computing the first-order magnetic gradients $\nabla\vb{B}$ and second-order Lorentz-field Hessians $\nabla^2(\vb{E}+\vb{v}\times\vb{B})$ from the PIC field snapshots. The results are shown in Fig.~\ref{fig:tga_err} and listed in Table~\ref{tab:tga_summary}.

\begin{table}[h]
    \centering
    \caption{Final cumulative third-order TGA error metrics at $T = 610\,\mathrm{fs}$ for $|\ell| = 4$ and $|\ell| = 10$ in the benchmark case ($n_e/n_c = 0.002$, $a_0 = 2.0$).}
    \label{tab:tga_summary}
    \begin{tabular*}{\textwidth}{@{\extracolsep{\fill}}cccccc}
        \toprule
        $|\ell|$ & $r_0\,[\mu\mathrm{m}]$ & $\eta_{\mathrm{Duhamel}}^{(3)}$ & $\eta_{\mathrm{Dyson}}^{(1)}$ & $\eta_{\mathrm{Duhamel}}^{(3)}/\eta_{\mathrm{Dyson}}^{(1)}$ & Fidelity loss $[\eta_{\mathrm{Dyson}}^{(1)}]^2$ \\
        \midrule
        $4$ & $0.0$ & $1.66\times 10^{-2}$ & $4.89\times 10^{-3}$ & $3.40$ & $2.39\times 10^{-5}$ \\
        $4$ & $1.0$ & $1.69\times 10^{-2}$ & $4.57\times 10^{-3}$ & $3.69$ & $2.09\times 10^{-5}$ \\
        $4$ & $2.0$ & $1.50\times 10^{-2}$ & $4.74\times 10^{-3}$ & $3.17$ & $2.25\times 10^{-5}$ \\
        \midrule
        $10$ & $0.0$ & $3.01\times 10^{-2}$ & $7.92\times 10^{-3}$ & $3.80$ & $6.27\times 10^{-5}$ \\
        $10$ & $1.0$ & $3.22\times 10^{-2}$ & $7.60\times 10^{-3}$ & $4.24$ & $5.78\times 10^{-5}$ \\
        $10$ & $2.0$ & $3.34\times 10^{-2}$ & $1.17\times 10^{-2}$ & $2.85$ & $1.37\times 10^{-4}$ \\
        \bottomrule
    \end{tabular*}
\end{table}

Three main points confirm that the quadratic TGA truncation is accurate:
\begin{enumerate}
    \item \emph{Small cumulative error and strong betatron phase cancellation} [Fig.~\ref{fig:tga_err}(a)]: Over the full $400\,\mathrm{fs}$ acceleration stage at $|\ell| = 4$, even the conservative nonperturbative Duhamel bound remains small, $\eta_{\mathrm{Duhamel}}^{(3)} = (1.50\text{--}1.69)\times 10^{-2} \ll 1$, for all three offsets. Including coherent quantum phase cancellation through the first-order Dyson amplitude lowers the error by a factor of $3.2\text{--}3.7$ to $\eta_{\mathrm{Dyson}}^{(1)} = (4.57\text{--}4.89)\times 10^{-3}$. This yields a wave-packet fidelity loss of only $(2.1\text{--}2.4)\times 10^{-5}$ and keeps any gauge-invariant mode-weight error well below $1\%$.
    \item \emph{Relative importance of the three error terms} [Fig.~\ref{fig:tga_err}(b)]: Splitting $H_{\mathrm{FS}}^{(3)}$ at $r_0 = 2\,\mu\mathrm{m}$ shows that external Lorentz-field curvature ($\eta_{\mathrm{field,Duhamel}}^{(3)} = 1.45\times 10^{-2}$, $\eta_{\mathrm{field,Dyson}}^{(1)} = 3.36\times 10^{-3}$) is the largest contribution to the instantaneous cubic error, ahead of relativistic kinetic dispersion ($2.93\times 10^{-3}$ and $2.25\times 10^{-3}$, respectively) and magnetic-gradient coupling ($1.19\times 10^{-3}$ and $2.79\times 10^{-4}$). The field-curvature term shows the strongest oscillatory cancellation ($\sim 4.3\times$) across betatron breathing cycles, while relativistic dispersion accumulates more steadily.
    \item \emph{Behavior at higher topological charges} [Fig.~\ref{fig:tga_err}(c)]: Scanning $|\ell|$ from $0$ to $10$ at $T = 610\,\mathrm{fs}$ shows smooth growth that follows the theoretical $(|\ell|+1)^{3/2}$ scaling. Even at $|\ell| = 10$, the Duhamel bound and Dyson amplitude remain $\le 3.34\times 10^{-2}$ and $\le 1.17\times 10^{-2}$, respectively (fidelity loss $\le 1.4\times 10^{-4}$). This shows that the second-order TGA provides a reliable description of high-order vortex wave packets in matched plasma wakefields.
\end{enumerate}

\end{document}